\PassOptionsToPackage{dvipsnames}{xcolor}
\documentclass[sigconf]{acmart}

\usepackage{booktabs}
\usepackage{tabularx}
\usepackage{balance}
\usepackage{float}
\newcommand{\commentout}[1]{}
\newenvironment{transcript}{%
  \par\addvspace{6pt}%
  \begingroup\small
  \setlength{\parindent}{0pt}\setlength{\parskip}{3pt}%
  \noindent\rule{\linewidth}{0.4pt}\par\nobreak\vspace{1pt}%
}{%
  \par\nobreak\vspace{1pt}\noindent\rule{\linewidth}{0.4pt}\par
  \endgroup\addvspace{6pt}%
}
\AtBeginDocument{%
  }

\setcopyright{acmlicensed}

\copyrightyear{2027}
\acmYear{2027}
\setcopyright{cc}
\setcctype{by}
\acmConference[CHI '27]{Proceedings of the 2027 CHI Conference on Human Factors in Computing Systems}{May 10--14, 2027}{Pittsburgh, USA}
\acmBooktitle{Proceedings of the 2027 CHI Conference on Human Factors in Computing Systems (CHI '27), May 10--14, 2027, Pittsburgh, USA}
\acmDOI{10.1145/3856830.3876467}
\acmISBN{979-8-4007-3071-9/2027/05}

\setcitestyle{square}

\usepackage{graphicx} 

\title{Noemia: A Shared Thought Space for Asymmetric Multimodal Grounding in Human--AI Voice Dialogue}

\author{Jun Rekimoto}
\orcid{0000-0002-3629-2514}
\affiliation{%
\institution{Sony Computer Science Laboratories - Kyoto}
\city{Kyoto-shi}
\state{Kyoto}
\country{Japan}
}

\date{September 2026}

\begin{document}

\begin{abstract}
As AI interfaces shift from text to spoken conversation, they often give both parties the same single channel of alternating voices. We argue that this underuses machines' strengths. We propose \emph{asymmetric multimodal grounding}: humans speak and point, while the AI combines speech with a persistent, shared discussion map. \emph{Noemia} renders concepts, key points, and retrieved references, with visual updates paced to what users have heard. The user's cursor grounds ``this paper,'' while the AI highlights its referents. In a within-subjects study ($N=18$) comparing the integrated system with a voice-and-transcript baseline, participants reported a significantly better perceived grasp of discussion structure, easier return to earlier points, easier deictic referencing, and better access to related information, but also significantly more distraction and information overload; perceived attentional alignment did not differ significantly. The attentional cost of a display that the AI keeps reorganizing emerges as a central design challenge for AI-maintained shared surfaces.
(Project page: \url{https://lab.rekimoto.org/projects/noemia})
\end{abstract}



\begin{teaserfigure}
\centering
\includegraphics[width=0.83\textwidth]{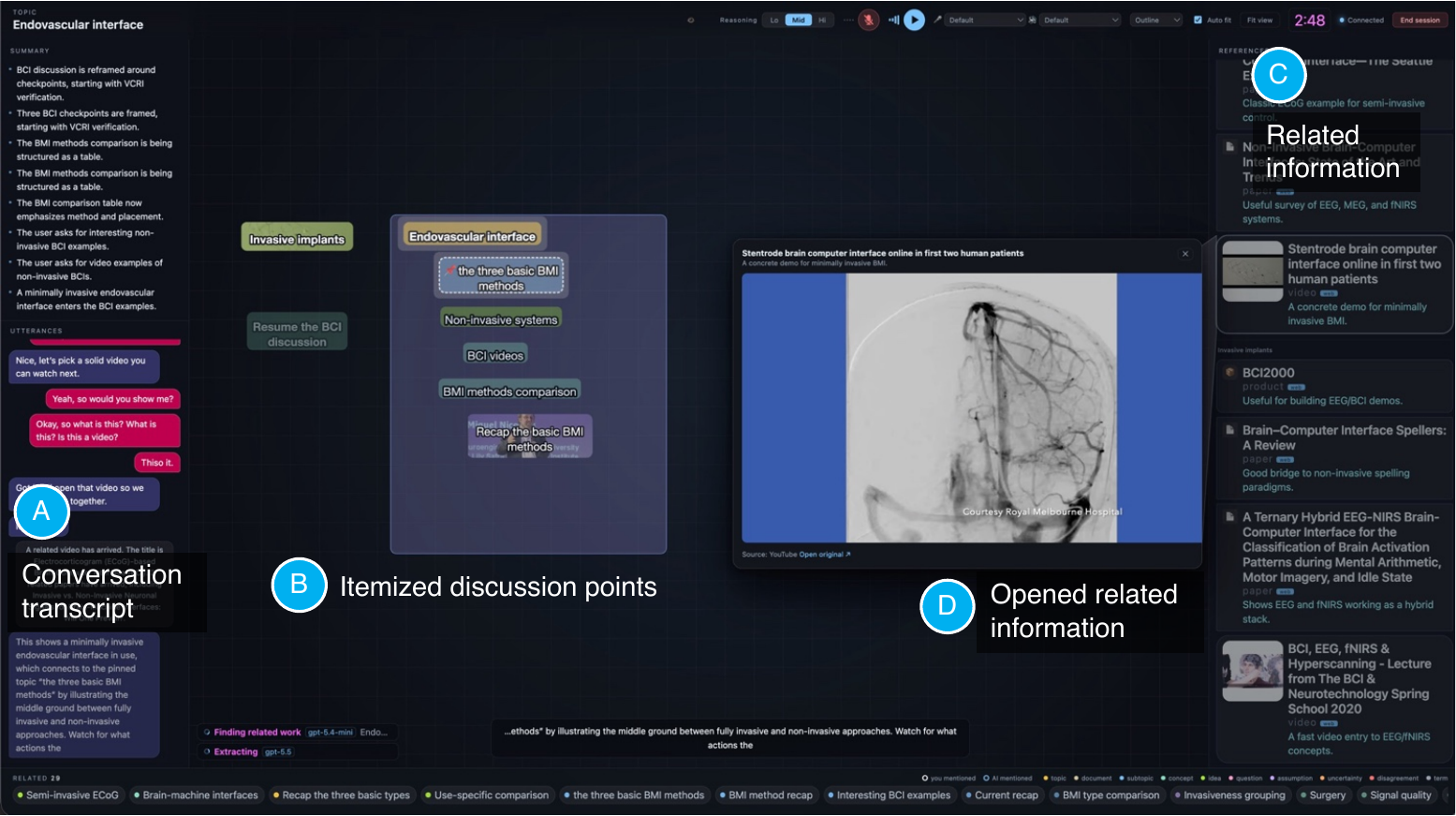}
\caption{The proposed Noemia interface, which realizes \emph{asymmetric multimodal grounding}: the user speaks and points, while the AI pairs its voice with a persistent, jointly visible surface that it maintains. The conversation transcript (A) and the itemized discussion points (B) are continuously updated as the discussion proceeds. Related information appears on the right (C) and can be opened and inspected in place (D). A dock along the bottom holds items shelved from the board.
Users can point to on-screen objects with the cursor and refer to them with expressions such as ``this'' and ``that one.''
}
\Description{Screenshot of the Noemia interface on a dark background: a conversation transcript column on the left (A), an itemized discussion map of boxed headings with indented rows in the center (B), a column of reference cards with thumbnails on the right (C), an opened document preview window (D), and a dock of shelved topic chips along the bottom.}
  \label{fig:screen}
\end{teaserfigure}

\maketitle

\section{Introduction}

\makeatletter
\@ifundefined{flushitems}{%
\newenvironment{flushitems}{\begin{list}{}{%
  \setlength{\leftmargin}{1.2em}\setlength{\itemindent}{-1.2em}%
  \setlength{\labelwidth}{0pt}\setlength{\labelsep}{0pt}%
  \setlength{\itemsep}{2pt}\setlength{\parsep}{0pt}%
  \setlength{\topsep}{4pt}}}{\end{list}}}{}
\makeatother

Voice interaction with AI is fast becoming a practical mode of everyday
computing. Speech is quick to produce, leaves hands and eyes free, and
lets people voice incomplete thoughts, qualifications, and follow-up
questions with little effort; recent voice-based systems add
low-latency responses, interruption, and increasingly fluid
full-duplex exchange. Interaction with AI thus looks progressively
more like human--human conversation.

\begin{figure}
\centering
\includegraphics[width=0.95\columnwidth]{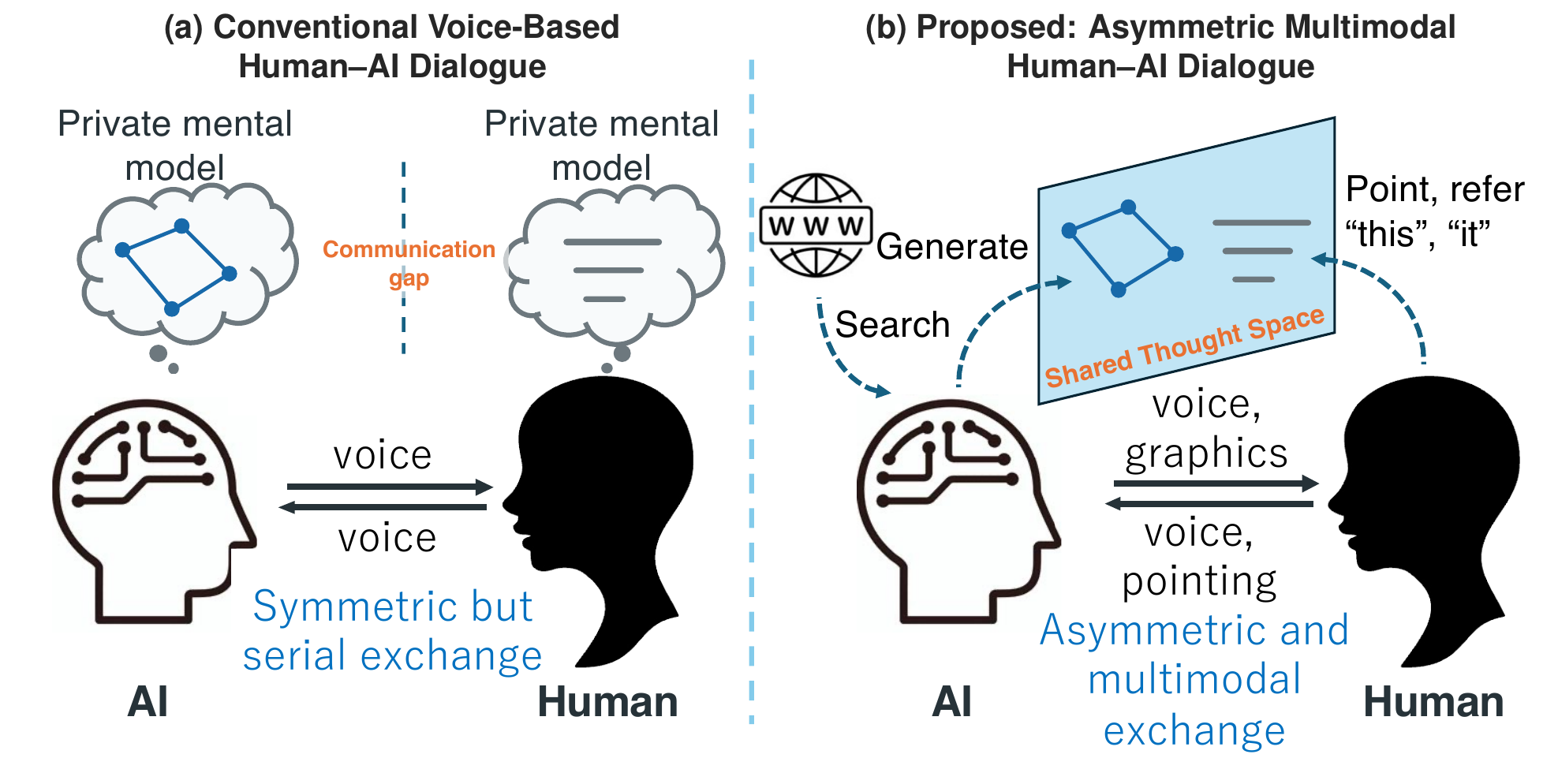}
\caption{Two styles of human--AI dialogue. (a) Conventional voice-based
interaction gives both parties the same single spoken channel; the
exchange is serial, and each party's picture of the discussion stays
private. (b) The proposed asymmetric multimodal grounding: the AI
maintains a jointly visible shared thought space, and both parties
point into it.}
  \Description{Two-panel diagram. Left, labeled conventional voice-based human-AI dialogue: an AI head and a human silhouette exchange voice arrows, each with a private thought bubble; annotated symmetric but serial exchange. Right, labeled proposed asymmetric multimodal human-AI dialogue: an AI head and a human exchange voice, graphics, and pointing arrows around a shared panel labeled shared thought space, which the AI fills via search and generation and the human points into; annotated asymmetric and multimodal exchange.}
  \label{fig:style}
\end{figure}

We argue, however, that reproducing human--human conversation should not be
the default goal of human--AI interaction. Human dialogue is not always symmetric: people take
asymmetric roles and modalities, as when one participant writes on a
whiteboard while the others talk~\cite{conklin2006dialogue,fussell2000coordination,kraut2002sharedVisual}.
That asymmetry, however, divides the same abilities among participants
of the same kind, and it is bounded by those abilities: whoever stands
at the whiteboard writes at the speed of a hand and can fall behind
the talk. Human dialogue, in either form, is shaped by what people can
do. Conventional voice interfaces inherit this shape when they give
the human and the AI the same single channel of alternating voices
(Figure~\ref{fig:style}a). Although familiar and socially
legible, this design underuses the distinctive capabilities of
computational systems.

Humans and AI have different, complementary interaction capabilities.
People can formulate intentions quickly through speech, point effortlessly
to visible objects, and use situated expressions such as ``this,'' ``that
one,'' or ``the previous idea.'' AI systems, in contrast, can generate and
reorganize text, diagrams, references, and other visual representations at
computational speed, while preserving a detailed interaction history,
retrieving external information, and updating several visual
structures in parallel. The relevant distinction is not how capable
the AI is, but that its capabilities are differently distributed
across modalities; designing it as just another speaking participant
suppresses these differences instead of exploiting them. This asymmetry differs in kind from the asymmetry of roles in
human dialogue: it lies in the abilities themselves, not in their
division among participants of the same kind. There is therefore no
reason to confine human--AI dialogue to the form that human abilities
gave human conversation; doing so leaves the AI's abilities unused,
where an interface designed around the difference could exploit them,
in the spirit of Licklider's man--computer
symbiosis~\cite{licklider1960symbiosis}.

For casual conversation, this voice-only mold serves well. The limits
appear when one tries to \emph{think} with an AI: an involved
discussion or a brainstorm must hold many threads at once, return to
earlier points, and compare alternatives, and for that talk alone is
not enough. Spoken
responses unfold serially, must be consumed at the pace of their
delivery, and tax working memory;
interruption is possible but itself demands timing and a
social decision to take the floor. Prior work reports corresponding
differences between voice- and screen-based interaction in efficiency,
pacing, and exploration
\cite{williams2022goodToTalk,laban2023voiceText}: voice is valuable,
but not necessarily as the exclusive channel for both sides.

We therefore propose \emph{asymmetric multimodal grounding} as an
alternative design principle for human--AI dialogue
(Figure~\ref{fig:style}b). Rather than assigning
identical channels to both parties, the interface should allocate
modalities according to their respective strengths. Humans can primarily
speak and point, while AI can coordinate speech with persistent text,
visual structure, highlighting, and retrieved related resources.
Asymmetry here means not differences in authority, agency, or
intelligence, but a deliberate division of communicative labor between
participants with different capabilities.

Such asymmetry also introduces an interaction challenge: the
participants must still establish and maintain common ground. In human
collaboration, shared visual spaces, from whiteboards to shared
screens, reduce the effort required to describe
objects and actions, support deixis, and help collaborators understand
what has already been established
\cite{clark1991grounding,kraut2002sharedVisual,gergle2004languageEfficiency,gergle2013groundingAwareness}.
In human--AI dialogue, however, the conversational state is usually
just a chronological transcript, which records what was said but not
how concepts relate, which assumptions remain active, or what the
participants currently regard as central. Recent work has explored
interactive diagrams, structured information spaces, and malleable
interfaces for examining or organizing LLM outputs
\cite{jiang2023graphologue,suh2023sensecape,chen2025jelly}, yet these
systems primarily treat visual structure as an output to explore, not
as a continuously maintained grounding surface within a live spoken
dialogue. A parallel line of work maps live
\emph{human--human} discussion into diagrams as it happens, from
facilitated dialogue mapping~\cite{conklin2006dialogue} to LLM-generated
meeting maps~\cite{chen2025meetmap}. These systems demonstrably
shape their meetings, and their participants can work on the map;
the mapper itself, however, whether a trained facilitator or a
model, is not one of the interlocutors. What distinguishes Noemia
is
that the AI that maintains the representation is itself a party to
the conversation, connecting the human's pointing on that
representation with its own speech, turn by turn.

\commentout{
What is missing is not a better visualization of dialogue, but
an \emph{interaction model} in which a visual, mutually referable state is
one of the channels through which a human and an AI actually talk.
}

Based on these observations, we propose \emph{Noemia}, a shared thought space that embodies this
interaction model (Figure~\ref{fig:screen}).%
\footnote{This interaction style was first reported in a SIGGRAPH Asia 2026 poster abstract~\cite{rekimoto2026noemascape}, which
demonstrates the concept without any evaluation. This paper
contributes the complete system, the interaction techniques, and
their first empirical evaluation.}
Noemia investigates asymmetric multimodal
grounding: humans primarily speak and point, while AI uses speech,
persistent visual structure, highlighting, and external resources to
establish and maintain a revisable shared state of the dialogue. During a
low-latency, freely interruptible voice conversation, the system
continuously extracts concepts,
questions, assumptions, and relations into a persistent topic graph;
maintains an itemized representation of the current discussion; and
retrieves relevant papers, figures, web pages, and videos. The map is
drawn by a party to the conversation: it is the AI interlocutor's own
running interpretation, open to inspection and correction. We call the space \emph{shared} because it is jointly visible and
referable, not because its content is agreed
(Section~\ref{sec:repair}).
\commentout{
Because
a language model generates far faster than speech unfolds, the map
and captions are paced to what the listener has actually
\emph{heard}, so the display never runs ahead of the voice.
}
Users can point to any visible object and
refer to it with expressions such as ``this,'' while the AI highlights an
object whenever it refers to it in speech, with distinct colors marking
whose focus is whose; when they coincide, the overlap is rendered as
\emph{joint attention}, visible to the user and reported to the agent. The visual space is therefore not a summary
displayed beside the conversation but part of the dialogue itself: a
persistent, directly referable representation through which both
parties coordinate attention and revise their understanding.

\commentout{
Noemia builds on longstanding work in multimodal interactions,
including systems combining speech and pointing
\cite{bolt1980putThatThere,saktheeswaran2020touchSpeech}, and more recent
systems augmenting conversation with situated visuals
\cite{liu2023visualCaptions,dhanoa2026heyDashboard}. Its central
contribution is to connect these directions through a broader interaction
claim: as AI interfaces move from text chat toward spoken conversation,
they need not converge on the symmetric form of human--human dialogue.
Instead, human--AI interaction can be designed to be more effective by preserving the
naturalness of human speech while exploiting the persistence, parallelism,
and representational flexibility of computation.
}

\commentout{
We evaluated Noemia in a within-subjects study ($N = 18$) against a
voice-only baseline, around three questions: does our proposed model help
participants grasp the structure of a spoken discussion, do joint
attention and deixis work in conversation with an AI, and is the
continuously retrieved information useful? All three were answered
affirmatively, at no measurable workload cost, with pointing used
constantly throughout.
}

\commentout{
The study also sharpened the principle's flip
side: a surface that moves itself during a live conversation
competes for the very attention it serves; the study's only
significant reversals were its two attention items. Display
instability, more than information volume, is thus the central design
challenge for asymmetric grounding.
}

This work makes three contributions:

\begin{flushitems}
    \item \textbf{1.} We articulate \emph{asymmetric multimodal grounding} as a design
    principle for human--AI dialogue: because a person and an AI differ in capability, their
    dialogue need not take the form of human--human conversation. It
    builds on work on grounding, shared visual workspaces, and
    human--machine function allocation.

    \item \textbf{2.} We build \emph{Noemia}, a working shared thought space that
    realizes this interaction model, together with its interaction
    techniques: the AI interlocutor itself draws and maintains a
    persistent, incrementally updated topic graph, paced to what the
    listener has heard, with structured discussion points and
    retrieved resources, inside a full-duplex voice conversation;
    bidirectional deixis grounds reference on this surface, with
    cursor-grounded reference for the human, speech-triggered
    highlighting for the AI, and the explicit marking of \emph{joint
    attention} when the two converge on the same object.

    \item \textbf{3.} We provide empirical evidence from a within-subjects study
    ($N = 18$) that, compared with a voice-and-transcript baseline,
    the integrated system improves the perceived structure of a
    spoken discussion, supports deictic reference that participants used and perceived to work, and
    delivers information participants rate as useful, with a higher
    sense of accomplishment. The study does not isolate individual mechanisms; perceived
    attentional alignment did not differ significantly, and participants reported
    significantly more distraction and information overload.
\end{flushitems}

\section{Related Work}

Noemia sits at the intersection of voice interaction, conversation
mapping, LLM sensemaking interfaces, grounding theory, and deixis.

\subsubsection*{Foundations: Grounding and External Representations}

\commentout{
Two bodies of work older than HCI itself form the premise of this
paper.
}

In psycholinguistics, Clark and Brennan describe conversational
\emph{grounding}: participants present information, give evidence of
understanding, and repair misunderstandings, and each medium supports
this process differently.
Speech is immediate and low-cost but offers
little reviewability, while persistent representations are reviewable
and revisable~\cite{clark1991grounding}. In cognitive science,
external representations are known to offload working memory and
enable operations that are hard to perform in the head
\cite{scaife1996external,kirsh2010external}. Classic CSCW studies
brought the two together for human collaboration: a shared visual
workspace reduces the words needed to identify objects, increases
deictic reference, and improves task performance
\cite{kraut2002sharedVisual,gergle2004languageEfficiency}, supporting
both conversational grounding and awareness of the task state, though
seeing the same thing does not by itself establish common ground
\cite{gergle2013groundingAwareness}. Noemia rests on this premise and
asks what these findings become when one party is an AI and the
workspace is generated from the dialogue itself.

\subsubsection*{Symmetry and Asymmetry in Dialogue}
\label{sec:symmetry}

Human dialogue is itself not uniformly symmetric. In
collaborative physical tasks, helper and worker hold different
roles, knowledge, and means of acting on a shared visual
space~\cite{fussell2000coordination,kraut2002sharedVisual}; in
dialogue mapping, one participant maintains the map while the others
talk~\cite{conklin2006dialogue}. In both cases the asymmetry is one of
role among participants of the same kind, and it is bounded by what a
person can do: whoever holds the pen writes at the speed of a hand,
and dialogue mapping accordingly treats keeping the map abreast of
the conversation as a skill that a facilitator must
learn~\cite{conklin2006dialogue}.

Media can exploit what they do better instead of imitating
face-to-face interaction~\cite{hollan1992beyond}, functions have
long been allocated between people and machines by their
strengths~\cite{fitts1951human,licklider1960symbiosis,horvitz1999mixed},
and a person and a machine have unequal access to the situation they
share~\cite{suchman1987plans}. Yet people readily apply social
expectations to computers~\cite{nass1994casa}, which may explain why
voice interfaces converge on human-like conversation.

The asymmetry we emphasize differs from these role asymmetries
in its source. A role asymmetry redistributes the same abilities; the
asymmetry between a person and an AI lies in the abilities
themselves. An AI can draw a diagram or present related material in
an instant and revise a map of the discussion at the pace of the
talk. Human dialogue, whatever its roles, is shaped by what people
can do, and a human--AI dialogue confined to that shape leaves the
AI's abilities unused~\cite{hollan1992beyond,licklider1960symbiosis}.

\subsubsection*{Voice-Based and Multimodal Human--AI Interaction}

Modalities are complementary rather than interchangeable. This point
was made early for multimodal input~\cite{oviatt1999myths} and has
been borne out for assistants: voice supports fluid, fast-paced exchange, while text
is more efficient for reviewing and comparing information
\cite{laban2023voiceText,williams2022goodToTalk}.

Recent spoken dialogue systems increasingly support interruption,
backchannels, and full-duplex interaction.
An LLM-powered voice agent supporting barge-in and backchannels was
perceived as more natural, engaging, and fluent than a conventional
turn-based agent~\cite{liu2025bargeIn}, and full-duplex speech models
reduce latency and let a system listen while speaking~\cite{ma2025listenWhileSpeaking,wang2024fullDuplex}.
These systems do not, however, address a separate limitation of voice:
spoken output unfolds serially and is hard to review, compare, or
navigate once heard. Memoro tackles one facet with an LLM that
retrieves one's past conversation on demand
\cite{zulfikar2024memoro}, but as private recall assistance, not as a
shared representation both parties can see.

Voice is particularly effective when coordinated with situated visual
feedback: Diana combines voice, pointing, and highlighting over a
dashboard, and its users valued highlights for orienting attention~\cite{dhanoa2026heyDashboard}; voice facilitation likewise increased
engagement with visual material~\cite{williams2022goodToTalk}.
These
systems ground dialogue in a \emph{pre-existing} display; in Noemia
the workspace is generated from the dialogue itself.

Industry concepts, from Apple's Knowledge
Navigator~\cite{apple1987knowledgeNavigator} to full-duplex assistants
with visual responses~\cite{openai2026gptLive} and deictic
pointing~\cite{baranes2026magicPointer}, likewise maintain no
persistent, revisable representation of the evolving dialogue.

\subsubsection*{Mapping Conversations in Real Time}

Turning a live discussion into a growing diagram has a long lineage of
its own. In IBIS-based \emph{dialogue mapping}, a trained human
facilitator captures the issues, positions, and arguments of a meeting
as a graph that participants watch~\cite{conklin1988gibis,conklin2006dialogue}.
Ambient displays such as Conversation Clock showed that even a
minimal real-time visualization of who is speaking changes group
behavior~\cite{bergstrom2007conversationClock}.
TalkTraces visualizes the
topics and agenda coverage of a meeting in real time~\cite{chandrasegaran2019talktraces}, and ClassInSight structures
classroom discussion to support teacher reflection~\cite{ngoon2024classinsight}.
Serendipity Wall listens to a group discussion with real-time speech
recognition to retrieve and project related research
onto a shared wall~\cite{imamura2024serendipityWall}.
Most recently, MeetMap uses LLMs to build
dialogue maps of online meetings as they happen, comparing AI-drawn and
human-drawn variants of the map~\cite{chen2025meetmap}.

In these systems, the mapped conversation is human--human.
In Noemia, the AI
is itself one of the two speakers: the map is drawn by a party to the
conversation, paced to what the listener has heard, and pointed into
by both.

\subsubsection*{Graphical Interfaces for LLM-Based Sensemaking}

A growing body of work investigates alternatives to linear chat interfaces
for complex information tasks. Graphologue transforms streamed LLM
responses into interactive node-link diagrams, allowing users to inspect
entities and relationships and issue context-specific follow-up prompts
through direct manipulation~\cite{jiang2023graphologue}.
Its formative
study cataloged the limits of linear chat (verbose responses,
information scattered across turns, no direct handle on earlier
content), and its evaluation showed that diagrams help users grasp key
concepts and relationships.

\commentout{
, while also showing the importance of controlling diagram
complexity and maintaining links between diagrams and source text.
}

Sensecape supports nonlinear exploration by letting users spatially
organize LLM-generated content across levels of
abstraction~\cite{suh2023sensecape}, enabling broader exploration and
hierarchical knowledge structures. Other work on
generative and malleable interfaces allows users to create and customize
task-specific information spaces through a combination of natural language
and direct manipulation~\cite{chen2025jelly}.
Collaborative Canvas uses a shared graphical canvas in which
humans and an LLM contribute and organize ideas~\cite{gonzalez2024collaborativeCanvas}.

These systems show the value of moving beyond linear prompt--response
sequences. Noemia differs in its channel (continuous
spoken dialogue rather than typed prompting), in what the graph
represents (the evolving state of a multi-turn discussion rather than
the structure of an individual response), and in the graph's role as a
shared referential resource that both parties point into: part of the
dialogue medium, not only a visualization of its output.

Research on augmenting synchronous conversation with automatically selected
visuals provides another relevant precedent.
Idea Expander displayed pictures triggered by the content of a text chat to
stimulate group brainstorming~\cite{wang2010ideaexpander}.
Visual Captions proactively suggests and displays images during human--human video
conversations~\cite{liu2023visualCaptions}.
\commentout{; its laboratory and deployment
studies found that on-the-fly visuals could support explanation,
disambiguation, and engagement, while also revealing risks of distraction
and inappropriate proactivity.
}
RealityTalk lets a presenter summon and
manipulate augmented-reality visuals by speaking during a live talk~\cite{liao2022realitytalk}.
Users' appetite for such augmentation varies, and visuals must earn
their place~\cite{hearst2019chart}.
Noemia extends this direction from
transient augmentation to a persistent representation.
\commentout{
: retrieved
references, figures, and the agent's own diagrams land in the
discussion's structure rather than passing by.
}

\subsubsection*{Deictic Interaction and Joint Attention}

Bolt's ``Put-That-There'' demonstrated that simultaneous voice
and gesture allow users to refer economically to graphical objects using
pronouns and other deictic expressions~\cite{bolt1980putThatThere}.
Later multimodal systems combined speech with pen, touch, and gaze to
disambiguate reference; in network visualization, users strongly
preferred combined speech and touch because the modalities complement
each other~\cite{saktheeswaran2020touchSpeech}.

Deixis also provides evidence of joint attention: successful reference
requires the participants to coordinate not only a linguistic expression
but also its target. Dual eye-tracking studies show that this coordination
has measurable value: simply seeing a partner's gaze location speeds
referential communication during collaborative search, in some conditions
more than speech itself~\cite{brennan2008sharedgaze}. In human--AI
interaction, the coordination must be bidirectional. The human needs a
low-cost way to indicate the object under discussion, while the system
must make its own referent visible and correctable. Eye2Eye addresses
this problem through gaze, gesture, and AR highlights in a shared
first-person scene~\cite{teng2026eye2eye}; Diana uses pointing and visual
highlighting within a dashboard~\cite{dhanoa2026heyDashboard}; and
GazePointAR resolves a voice assistant's pronouns (``what is this?'')
from gaze and pointing at physical objects in wearable AR
\cite{lee2024gazepointar}. These systems ground deixis in a
pre-existing scene or display.

Noemia instead applies bidirectional deixis to objects that the
conversation itself generates. A user's cursor grounds expressions
such as ``this'' and ``that one'' in nodes, key points, and retrieved
resources; in the reverse direction, an object named by the AI is
highlighted, and when the two coincide Noemia renders the overlap in
a third color and reports it to the agent as \emph{joint attention}.

\commentout{
a state the agent treats as an anchor for deepening the
current thread. Because these objects persist across turns, deixis also
supports nonlinear navigation: either party can return to an earlier
topic without reconstructing its verbal description. Pointing and
highlighting thus serve not merely as input and output techniques but
as mechanisms for maintaining and repairing the shared state of an
evolving human--AI dialogue.
}

\subsubsection*{Sci-Fi Visions of Human--AI Interaction}

Science fiction has provided \emph{diegetic prototypes} for future
interaction paradigms
\cite{kirby2010diegetic,shedroff2012makeItSo}, and it portrays two
visions of human--AI interaction. Systems such as Samantha in
\emph{Her} emphasize human-like, primarily voice-based conversation
\cite{jonze2013her}. In contrast, HAL 9000 in \emph{2001: A Space
Odyssey}, WOPR in \emph{WarGames}, and JARVIS in the \emph{Iron Man} films
combine speech with diagrams, simulations, diagnostic information, and
manipulable visual models~\cite{kubrick1968spaceOdyssey,badham1983wargames,favreau2010ironMan2}.
These depictions anticipate AI that communicates through generated
visuals as well as speech.
Noemia operationalizes this vision as \emph{asymmetric multimodal grounding}.

\begin{figure*}
  \centering
  \includegraphics[width=0.85\textwidth]{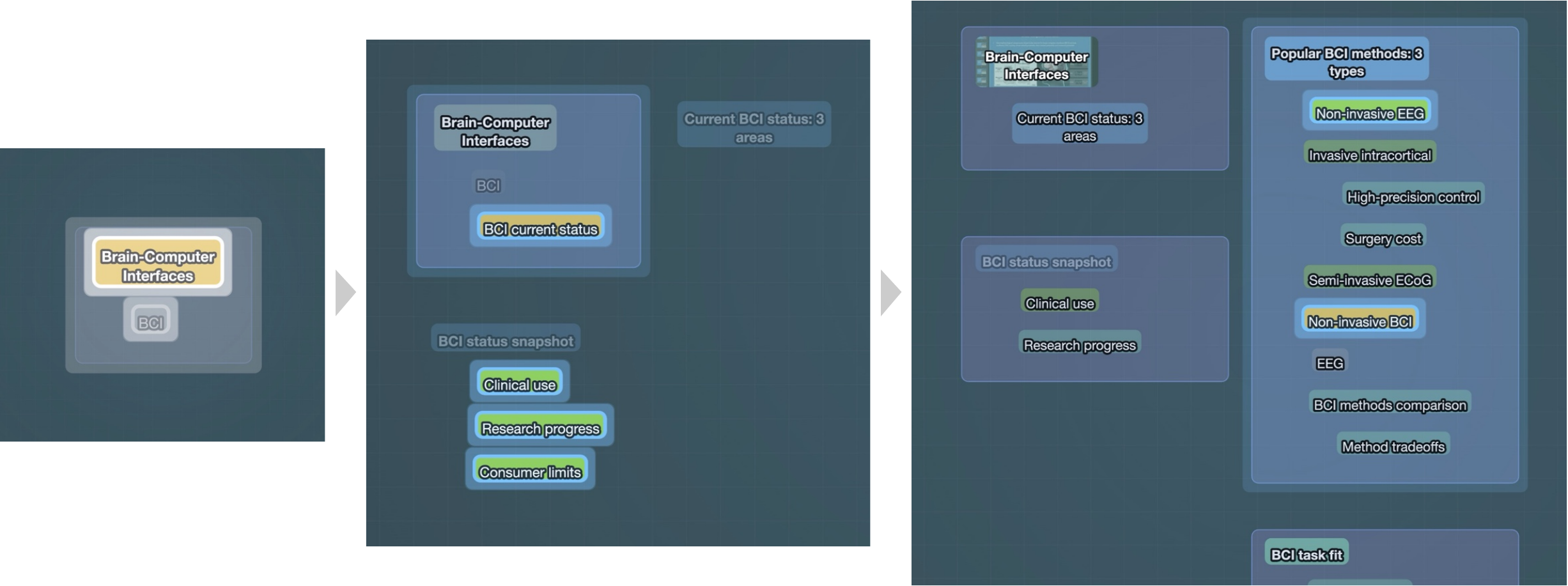}
  \caption{
Three snapshots of the discussion map from one conversation. The map
grows and evolves with the dialogue between the user and the AI,
holding the current points of discussion.
  }
  \Description{Three screenshots of the discussion map at successive moments in one conversation, growing left to right from a single small heading box to several boxes containing labeled rows such as popular BCI methods with items non-invasive EEG and invasive intracortical.}
  \label{fig:graph}
\end{figure*}

\begin{figure}
  \centering
  \includegraphics[width=0.9\linewidth]{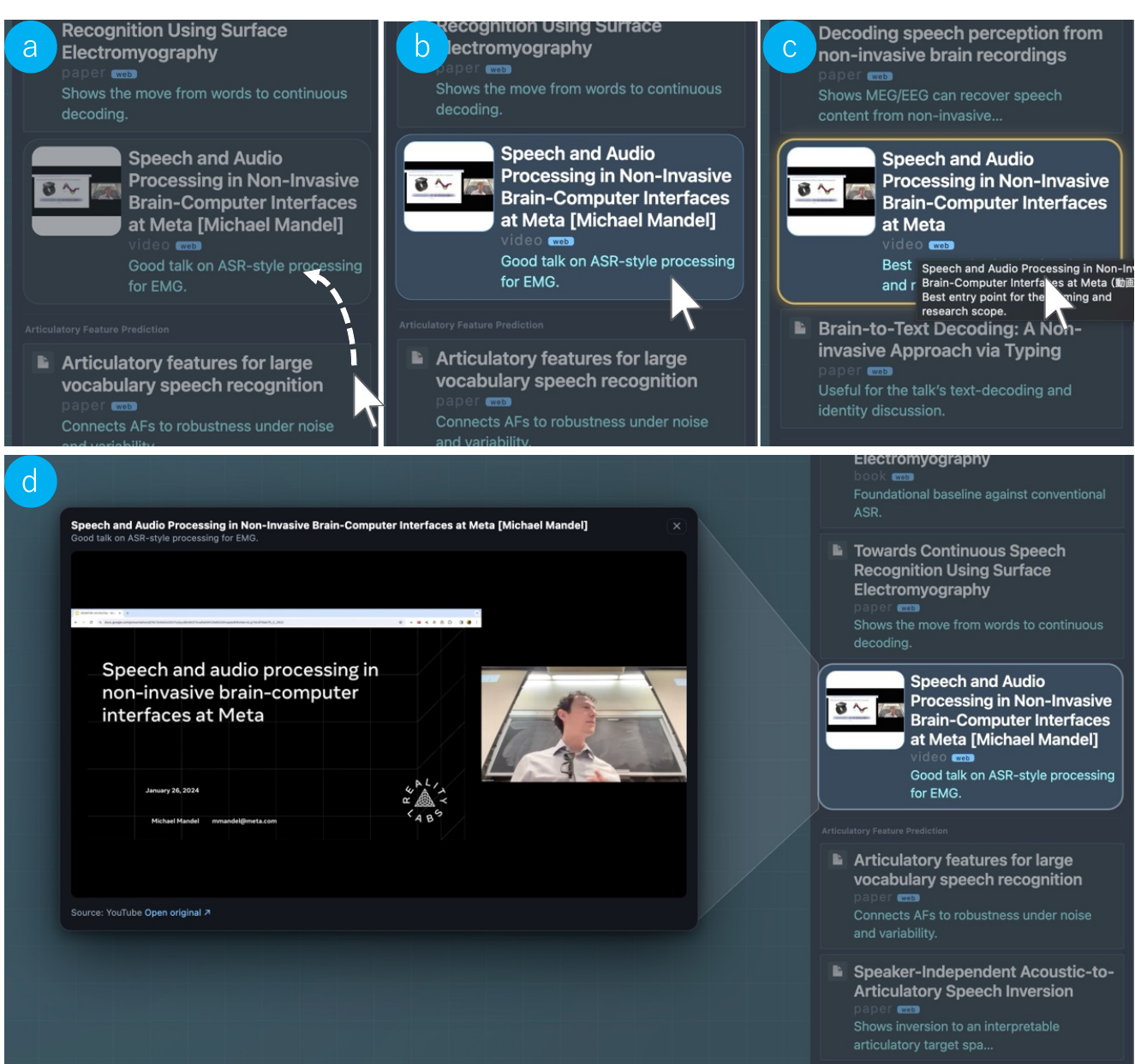}
  \caption{
  Bidirectional deictic interaction:
  The user moves the cursor over an object of interest (a), causing it to be highlighted (b).
  When the AI also attends to the object, the highlight turns gold, indicating joint attention (c).
  The user can then say \emph{``Explain this''} or \emph{``Show me this,''} and playback begins (d).
  }
  \Description{Four screenshots labeled a to d: the cursor moves over a reference card; the card gains a bright border; the border turns gold, indicating joint attention; a video window opens and plays the referenced talk.}
  \label{fig:pointing}
\end{figure}

\begin{figure}
  \centering
  \includegraphics[width=0.8\linewidth]{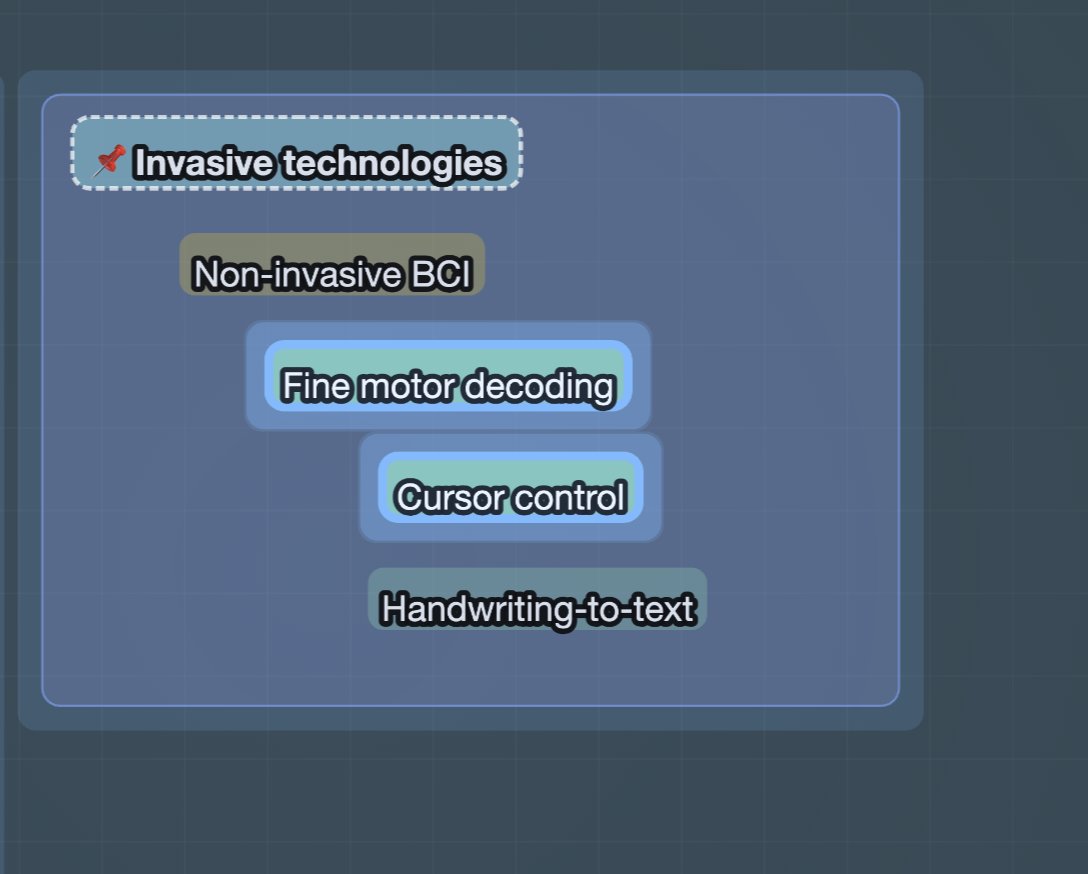}
  \caption{
Users can also click to pin an
object, indicating a more sustained
interest in the topic; pinned items never decay.
  }
  \Description{Screenshot of a discussion-map box whose heading row, invasive technologies, has a dashed outline and a red pin icon indicating it is pinned; the rows below it are unpinned.}
  \label{fig:pin}
\end{figure}

\section{Noemia System Design}
\label{sec:system}

Noemia is a discussion partner that one talks \emph{with} (Figure~\ref{fig:screen}).
It couples a realtime voice agent
with a shared visual surface, a whiteboard-like map of the ongoing
discussion that both parties can see, point at, and refer to. We first state the design goals, then describe the interaction and
the architecture behind it.

\subsection{Design Goals}
\label{sec:goals}

The needs identified in Section~1 give three design goals.

\begin{flushitems}
    \item \textbf{DG1 (Persistent structure).} Keep the structure
    of the discussion on view, so that either party can return to an
    earlier point.
    \item \textbf{DG2 (Cheap reference).} Let the user point and say
    ``this'' instead of re-describing an object, and show what the AI
    refers to.
    \item \textbf{DG3 (Related material).} Bring in related material
    without interrupting the conversation.
\end{flushitems}

Two implementation requirements support all three goals:
low-latency, interruptible voice, and a display consistent with what
has been heard.

The goals took shape during iterative prototyping. The shared
representation (DG1) and deictic reference (DG2) are the core
mechanisms; retrieval (DG3), generated tables and diagrams, and the
document, writing, and consultant agents are supporting features.

Three trade-offs shaped the design: following the conversation
versus stable positions (layout), keeping earlier points versus
clutter (retirement and the dock), and responsive voice versus slow
results (background agents).

\subsection{Interaction}
\label{sec:interaction}

\subsubsection*{Voice interaction}
The user converses with the agent by voice, hands-free, in ordinary
turn-taking. The dialogue is fully duplex and the user can
interrupt at any time. The onset of user speech silences
the agent and cancels its remaining utterance, so a long explanation
never holds the floor. A live transcript of both parties scrolls on
the left.

\subsubsection*{The discussion map}
\label{sec:map}
As the conversation proceeds, a background extraction process distills
it into labeled concepts, and the screen composes them into a
discussion map, which grows and evolves with the conversation
(Figure~\ref{fig:graph}). Each
heading becomes a box and the points under discussion become indented
rows inside it.
Topics that fall out of the discussion fade and retire to the dock at the bottom of the screen.

\emph{Layout.} Early prototypes drew the discussion as a
force-directed node-link graph, in which adding one concept displaced
many others; the box-and-row layout was adopted because it grows by
appending.

\emph{Updating, stability, and retirement.} The extractor reports
concepts and proposes merges; a deterministic component applies them
and manages object identity and retirement. An object's importance
rises when it is mentioned, pointed at, or listed among the key
points, and decays otherwise; below a threshold the object fades and
retires to the dock. Positions are retained except when regrouping,
merging, or growth requires movement, and retired groups leave gaps.
Updates are batched about every five seconds and held during
silence.

\emph{User control.} The map is not directly editable in the
evaluated build: the user cannot relabel, regroup, or delete an
object. A label or grouping the user disputes can be addressed only
through the conversation, since what is said enters the next
extraction and an unmentioned object decays and retires. Pinning
keeps an object on the map, and clicking a chip in the dock returns
the retired topic.

\emph{Color.} Fill color encodes the type of an object (topic,
concept, question, assumption, or disagreement, among others); white,
blue, and gold mark the user's pointing, the AI's highlight, and
their overlap. Labels are white with a dark outline so that they
remain legible on the lighter fills, and decayed objects are drawn at
reduced opacity so that they recede; their lower legibility is
intended (Figure~\ref{fig:graph}). The palette was chosen by the
designer's judgment, not from visual-perception research, and
neither contrast nor legibility under color-vision deficiency was
verified. End users can change the colors by editing a plain-text
theme file, which does not replace verification.

\subsubsection*{Automatically retrieved references}
The right-hand shelf serves as a related information deck.
As discussions develop, a background
search agent retrieves related work (papers, videos, articles) and
adds them as cards with thumbnails.
Clicking a card, or mentioning it while hovering the cursor over it, opens the source in place: papers
open as page images that can be leafed through with the scroll wheel,
figures cut from a paper stack into a single card deck, and YouTube
videos play inside the same window.
Since the agent knows which object the user is focusing on, one can also ask \emph{``explain this''} rather than opening it.

\commentout{
 When the agent wants to show a
paper, it preloads it in the background before offering, so
``would you like to see it?'' can be answered instantly.
}

\subsubsection*{Pointing, highlighting, and deixis}
The cursor is used for indicating the user's interest.
Hovering over any object, whether a concept
on the map, a bullet point, or a reference card, signals the user's
focus to the agent, and the agent's own attention is shown symmetrically as
highlights: it can light up a card to say \emph{``for example, there is
this paper.''} When both attend to the same object, it glows gold, a visible token
of {\em joint attention} (Figure~\ref{fig:pointing}). Deictic language rides on
this channel: the user can hover over a card and simply say
\emph{``explain it''} or \emph{``show me this,''} and the reference
resolves against the current (or very recent) hover target. If the AI highlights the wrong object, the user can correct
it by voice (``not that one''), naming or pointing at the intended
object; this repairs the referent, not the map.
Clicking an object pins it, exempting it from decay
and flagging it as a point to return to (Figure~\ref{fig:pin}).

\subsubsection*{Tables and diagrams}
\begin{figure} 
  \centering
  \includegraphics[width=0.8\linewidth]{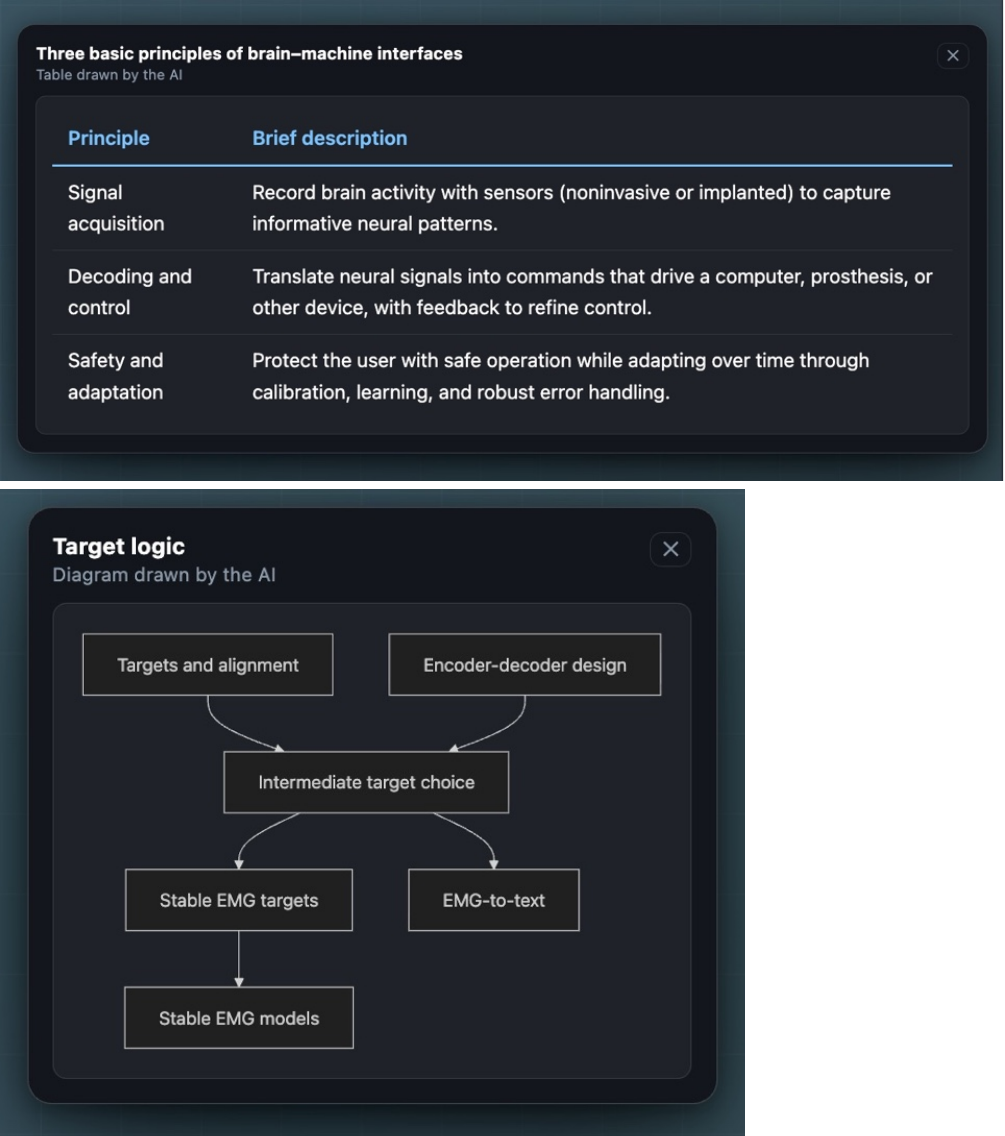}
  \caption{
  Noemia also generates and displays visuals in response to the flow of
  the discussion: a comparison table (top) and a flow diagram (bottom),
  both drawn by the AI during the conversation.
  }
  \Description{Two screenshots of AI-drawn visuals: a table titled three basic principles of brain-machine interfaces with principle and description columns, and a flow diagram of boxes connected by arrows titled target logic.}
  \label{fig:diagrams}
\end{figure}

When an explanation is better served by structure than by prose, the
agent also puts a visual on the right side of the screen: a comparison table, or a flow diagram rendered from
Mermaid markup (Figure~\ref{fig:diagrams}).
A slower observer agent may also propose a summary
diagram of the discussion when it judges that the argument has reached
a stable shape, introducing it verbally as its own suggestion.

\begin{figure*}
  \centering
  \includegraphics[width=0.85\textwidth]{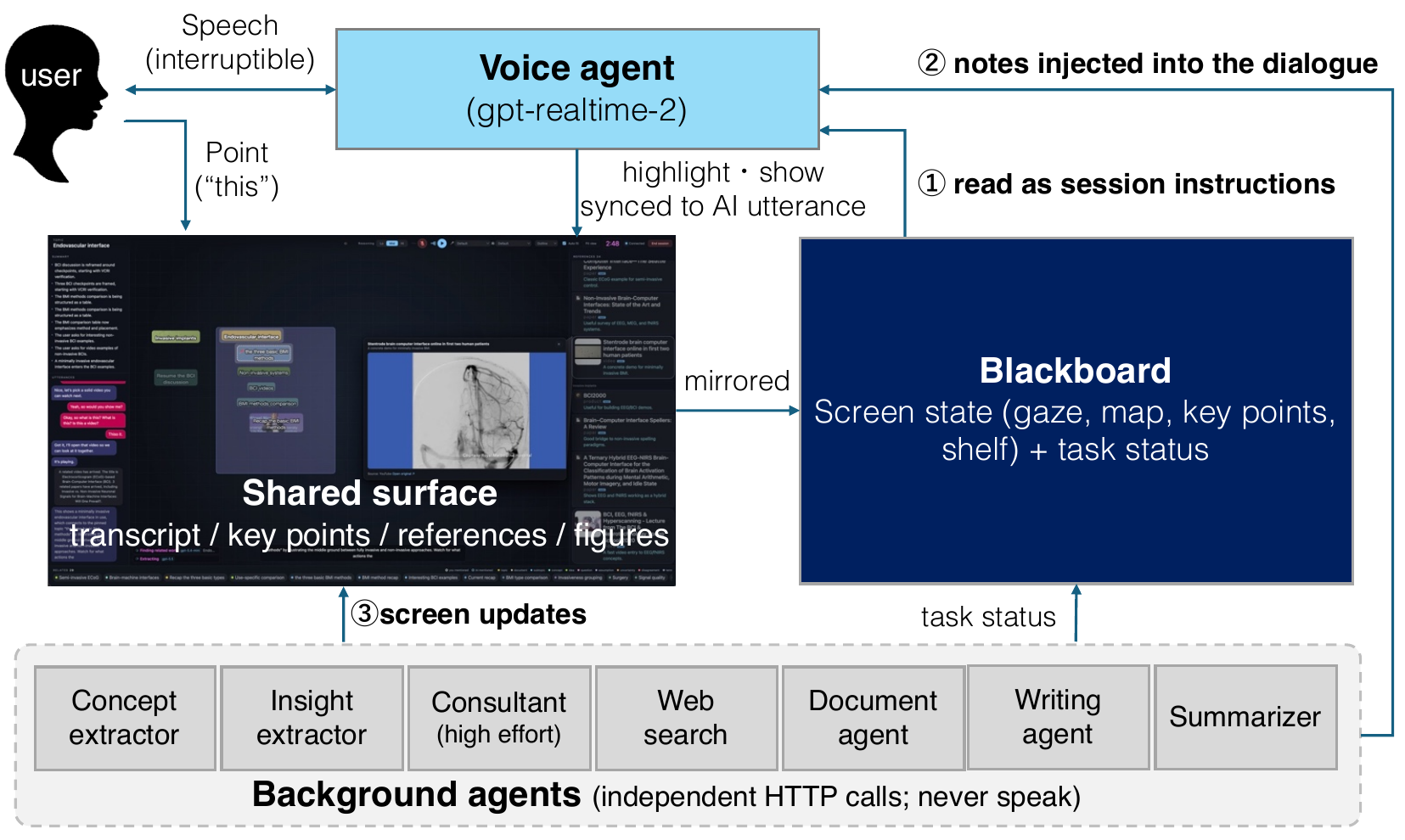}
  \caption{Noemia system architecture: one voice agent in front, a
  constellation of background agents behind. The background agents
  never speak, but reach the
  conversation through three channels: \textcircled{\scriptsize 1}
  a \emph{blackboard} mirroring the screen state and task status,
  rewritten as a whole each update and read by the voice agent as its
  session instructions; \textcircled{\scriptsize 2} one-shot notes
  injected into the dialogue, never read verbatim; and
  \textcircled{\scriptsize 3} the shared surface itself, on which both
  parties point.}
  \Description{Block diagram: a user and a voice agent exchange interruptible speech; both point into a shared surface shown as a screenshot; a blackboard box mirrors screen state and task status and is read by the voice agent as session instructions; a dashed box of background agents (concept extractor, insight extractor, consultant, web search, document agent, summarizer) sends screen updates, task status, and one-shot notes injected into the dialogue.}
  \label{fig:architecture}
\end{figure*}

\subsection{System Architecture}
\label{sec:architecture}

Figure~\ref{fig:architecture} shows the overall architecture of Noemia.

\subsubsection*{One voice in front, many agents behind}
Noemia's design principle is that
\emph{the audio pipeline never waits for anything} (the low-latency requirement).
The frontend is a realtime voice agent (\texttt{gpt-realtime-2},
held on a persistent WebSocket) that is the only entity that ever
speaks.\footnote{The GPT-Live API, announced by OpenAI on this
paper's submission date (cf.\ the earlier GPT-Live product
announcement~\cite{openai2026gptLive}), is described as enabling a
realtime voice agent to be combined with backend agents, a
configuration we presume is close to the one described here. Noemia
was built and evaluated on \texttt{gpt-realtime-2}, which predates
that API. We do not claim this front/back-end composition itself as
a contribution; the paper's claims concern the shared surface and
the asymmetric grounding interaction built on top of it.}
Behind it works a constellation of specialist agents, each an
independent HTTP call to a separate reasoning model, so the front is
never blocked: a fast concept extractor (a small model firing every
few seconds), a slow insight extractor (a larger model surfacing
implicit assumptions and axes of disagreement every few minutes), a
web-search agent for
related work, a document agent that ingests dropped PDFs and re-reads
them on demand, a writing agent that composes files from the
discussion, a consultant agent run at high reasoning effort for
questions that deserve minutes of thought, and a summarizer that archives
the session.

\emph{Why this set of agents.} The voice model is tuned for
latency and holds the floor. A task that takes longer than a
conversational turn, or that must proceed while the user is speaking,
would either stall the voice or be done badly inside it, so each such
task is handed to a background agent (the third trade-off of
Section~\ref{sec:goals}). The set was not fixed in advance: an agent
was added during prototyping whenever a task was found to need more
time, more transcript, or a stronger model than a voice turn allows,
which is why the agents differ in time scale and reasoning depth. By
what they contribute, they form three groups: the two extractors
maintain the shared representation (DG1), the web-search and document
agents supply material (DG3), and the consultant, writing, and
summarizer agents do work that accompanies the conversation but does
not fit into a turn and serve no design goal directly. The extractors
and the related-work search are driven by the transcript, run on
their own, and write to the screen; the others run only when the
voice agent calls them as tools in response to a request, and their
results return to the voice agent through the channels described
below.
\commentout{
, and a text-to-speech announcer that voices system
notifications directly to the speaker, in a voice distinct from the
agent's, bypassing the dialogue entirely.
}

\subsubsection*{How the back talks to the front}
Background agents never speak and they reach the conversation through
three channels. First, the \emph{session instructions}, used
as a shared blackboard: after every
extraction, the system rewrites the realtime agent's instructions with
the current state of the screen (the map, the key points, the shelf,
what the user is pointing at, what the background tasks are doing), so
that whatever is visible to the user is also ``visible'' to the voice.
Second, \emph{non-spoken injection}: one-shot events such as search
results or a consultant's answer are inserted into the conversation as
system messages marked never-to-be-read-aloud, and a response is
solicited only when four suppression flags allow it (the agent is not
already generating, the user is not speaking, no video is playing, and
no previously generated audio is still sounding). This discipline
prevents the agent from talking over the user or repeating itself.
Third, the \emph{screen itself}: results are shown, cards are lit, and
the agent is told not to repeat aloud what the screen has already
announced. Because information generation runs several times faster than
speech playback, the system also paces all transcript-derived updates
(captions, map growth, key-point highlighting) to the \emph{heard}
position of the audio, keeping eyes and ears in step (the synchrony requirement); deliberately
presented visuals (tables, declared key-point lists) are the
exception, posted first and then walked through in speech.

\subsubsection*{Implementation and development process}
The system comprises roughly 30,000 lines: a Python agent process
(audio pipeline, session control, background-agent bridges), a
browser client (map, layout, and pointing, on cytoscape.js), the
concept-graph and extraction modules, and an offline test suite that
replays recorded sessions to verify layout legibility, motion
budgets, and the speech--screen timing contracts. All model access is
direct HTTP.

Noemia was developed with vibe coding (Anthropic's Claude Fable, via
Claude Code). After an initial
prototype, the system was refined through natural-language
instructions (bug reports, design principles, reactions to live use)
that the coding agent turned into changes and regression tests.
The prompts given to each agent, which are also generated by vibe coding, are reproduced in Appendix~\ref{app:prompts}.

The build was frozen before the user study, and this section
describes that evaluated build.

\commentout{
over roughly six weeks this produced about 200 commits, and the
retained transcripts alone record more than 400 such
instructions.
Many of the interaction principles reported here
entered the system this way.
The build was frozen for the duration of
the user study; study-motivated changes resumed only afterwards.
}

\section{Evaluation}

\makeatletter
\@ifundefined{flushitems}{%
\newenvironment{flushitems}{\begin{list}{}{%
  \setlength{\leftmargin}{1.2em}\setlength{\itemindent}{-1.2em}%
  \setlength{\labelwidth}{0pt}\setlength{\labelsep}{0pt}%
  \setlength{\itemsep}{2pt}\setlength{\parsep}{0pt}%
  \setlength{\topsep}{4pt}}}{\end{list}}}{}
\makeatother

We conducted an IRB-approved, within-subjects study of how a shared
visual surface integrated into the dialogue changes the experience
of holding a discussion with a voice-based AI. The study compared Noemia with a
baseline limited to voice and a scrolling transcript, across two kinds
of discussion task, and was designed
around three research questions:

\begin{flushitems}
    \item \textbf{RQ1 (Grasp of the discussion's structure).} Does visualizing a
    spoken discussion in real time help participants grasp its
    structure: review it in organized form, see the overall picture,
    keep track of where it stands, and return to earlier points?
    (Questionnaire items (Table~\ref{tab:items} in Appendix~\ref{app:items}) B1--B5, B14--B15.)

    \item \textbf{RQ2 (Joint attention and deixis).} With both parties
    pointing at the same surface, do participants actually use
    deictic reference to it, do expressions such as ``this'' and
    ``the one before'' get through to the AI, and do participants
    feel that they and the AI are attending to the same things?
    (Items B6--B10, together with the interaction logs.)

    \item \textbf{RQ3 (Usefulness of related information).} Is the related
    material that Noemia continuously retrieves and displays during
    the conversation actually useful for the discussion: relevant,
    helpful, and timely? (Items B11--B13.)
\end{flushitems}

Each question was chosen to examine one design goal
(Section~\ref{sec:goals}): RQ1 for DG1, RQ2 for DG2, and RQ3 for
DG3. This mapping does not isolate the effect of individual
mechanisms (Section~\ref{sec:results-limits}), and the implementation
requirements (low latency, audio--visual synchrony) were not tested.
The post-trial questionnaire maps onto these questions one-to-one
(Table~\ref{tab:items}); the remaining items (B16--B17) and the
NASA-TLX monitor the costs of the added channel, and behavioral logs
and free-text comments complement it.

\commentout{
This section describes the
participants, apparatus, conditions, tasks, and procedure; results
follow in Section~\ref{sec:results}, and Section~\ref{sec:results-rq}
returns to the three questions.
}

\subsection{Participants}


We recruited 18 participants (P1--P18) through an online call for
participation; four background items (E1--E4) collected their
demographics, tabulated per participant in
Appendix~\ref{app:participants}. In brief, most were experienced
users of conversational AI (E1: median $7$ on a 7-point scale),
experience with talking to AI by voice varied widely (E2: median
$5$, range $1$--$7$), and twelve of the eighteen had a
computing-related background. Because
the system operates in both English and Japanese, each participant
chose the language in which they preferred to converse (Japanese: 16,
English: 2), and all instructions, questionnaires, and debriefings were
conducted in that language (the agent ran on the English version of
its prompts in the English sessions; Appendix~\ref{app:prompts}). Before the session began, each participant
read and signed an informed consent form and received a withdrawal
form allowing them to revoke consent at any time, including after the
session.

\subsection{Apparatus}


Participants sat at
a desk before a 40-inch display ($2560\times1440$ pixels) and wore a
wired headset (Sennheiser SC~60) for listening and speaking; a mouse
served for pointing at objects on the screen. The same hardware was
used in both conditions.

\commentout{
\begin{figure}[t]
  \centering
  \includegraphics[width=\linewidth]{figures/setup}
  \caption{Experimental setup. Participants conversed with the AI through
  a headset while facing a 40-inch display. In the baseline condition the
  display showed only the running transcript; in the Noemia condition
  it showed the shared visual surface.}
  \label{fig:setup}
\end{figure}
}

\subsection{Conditions}

We compared two interface conditions.

\begin{flushitems}
    \item \textbf{C1 (Baseline).} Voice-only interaction with the realtime speech
    model (\texttt{gpt-realtime-2}) plus a scrolling transcript of both
    parties' utterances, corresponding to the experience of current
    voice-assistant products. No concept map, key-point list, reference
    shelf, figures, or pointing were available.

    \item \textbf{C2 (Noemia).} The proposed system: the same voice
    interaction plus the shared surface of Section~\ref{sec:system}:
    the live concept map, key-point list, running summary,
    retrieved-reference shelf, on-screen figures and videos, and
    bidirectional pointing (the participant's cursor and the AI's
    highlights).
\end{flushitems}

Both conditions ran on the same software with a single configuration
switch that hid the visual components and withheld the corresponding
tools from the agent. The speech model, voice, latency, turn detection,
and transcript rendering were therefore identical across conditions.
The comparison thus evaluates the integrated system against a
voice-and-transcript baseline
(Section~\ref{sec:results-limits}).

This baseline suits the first question to ask:
whether the integrated design changes the experience of a spoken
discussion at all. It cannot establish an advantage over other
multimodal interfaces.

\subsection{Tasks}

Each participant discussed two topics with the AI, one in each
condition, for ten minutes each; the topics represent two kinds of
discussion.

\begin{flushitems}
\item \textbf{Topic X: ``The future of education in the age of AI''}
    A \emph{generative} task: explore how education might change with AI.
    Education gives every participant first-hand prior knowledge.

\item \textbf{Topic Y: ``Brain--Machine Interfaces (BMI)''}
    An \emph{investigative} task: learn the current state of BMI research through the
    conversation.
    BMI is roughly equally
    unfamiliar to non-specialists while offering natural axes of
    discussion (invasive vs.\ non-invasive, medical vs.\ consumer,
    ethics).
\end{flushitems}

\commentout{
Both tasks ended with a convergence step, announced at the start, so
that participants had a reason to return to earlier points rather than
only to diverge.
}

\subsection{Design and Counterbalancing}
\label{sec:design}

Interface condition (C1, C2) was manipulated within subjects: each
participant experienced both conditions, each paired with a different
topic (X, Y), so no participant saw the same topic twice. The
condition--topic pairing and the order of the two trials were
counterbalanced across participants, keeping the pairing fully
balanced (each topic was discussed nine times in each condition);
trial order was slightly uneven (C1 first for eight participants, C2
first for ten). An order check detected no difference by trial
position: neither the mean Part~A nor the mean Part~B score differed
between the first and second trial (exact Wilcoxon signed-rank,
$p = .14$ and $p = .56$); this bounds, but does not exclude, order
effects.

\subsection{Procedure}

\begin{figure}
  \centering
  \includegraphics[width=0.95\linewidth]{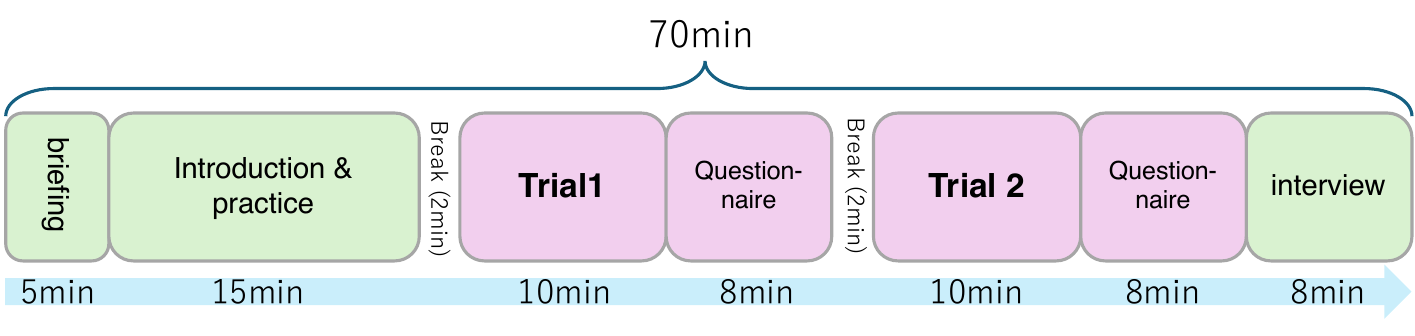}
  \caption{Session schedule (approximately 70 minutes per participant).}
  \Description{Timeline of the 70-minute session: briefing, 15-minute practice, first 10-minute trial, 8-minute questionnaire, second 10-minute trial, 8-minute questionnaire, and 8-minute open-ended debriefing.}
  \label{fig:schedule}
\end{figure}

Each session lasted approximately 70 minutes
(Figure~\ref{fig:schedule}). After a briefing (5~min),
participants practiced freely for 15 minutes; practice data were not
analyzed.
The participant then performed the two ten-minute discussion trials,
each followed by a web-form questionnaire (8~min). The four
background items (E1--E4; see \emph{Participants}) were answered once
at the head of the first questionnaire.
The questionnaire
was identical for both conditions (Table~\ref{tab:items}): a modified
raw NASA-TLX and 7-point Likert items on discussion support, worded in
terms of the participant's experience rather than of interface
elements, so that the same items were meaningful in the baseline.
The session concluded with an open-ended debriefing (8~min) in which
participants freely shared their impressions of the two conditions.
For the free-text questionnaire comments, we conducted a thematic
analysis~\cite{braun2006thematic} to identify recurring patterns
(36 comments in total): one author open-coded all comments, grouped
the codes into candidate themes, and consolidated them in a second
pass, cross-checking each theme against the quantitative results;
no inter-rater reliability was computed.
Counts such as ``eight participants'' in the results are numbers of
distinct participants whose comments expressed a theme.

\commentout{
\begin{table}[t]
  \caption{Session schedule (approximately 70 minutes per participant).}
  \label{tab:schedule}
  \centering
  \begin{tabular}{rl}
    \toprule
    Duration & Activity \\
    \midrule
    5~min  & Consent and explanation of the study \\
    15~min & System introduction and practice session \\
    2~min  & Break \\
    10~min & Trial 1 \\
    8~min  & Post-trial questionnaire (web form) \\
    2~min  & Break \\
    10~min & Trial 2 \\
    8~min  & Post-trial questionnaire (web form) \\
    8~min  & Open-ended debriefing \\
    \bottomrule
  \end{tabular}
\end{table}
}


All sessions were screen- and audio-recorded; both conditions logged
the full transcript and the internal concept-extraction output, so
the same structural measures could be computed for both. The Noemia
condition additionally logged cursor hover, cursor--highlight
overlaps, and interactions with on-screen references.

\subsection{Results}
\label{sec:results}

\begin{figure*}[t]
  \centering
  \includegraphics[width=0.9\textwidth]{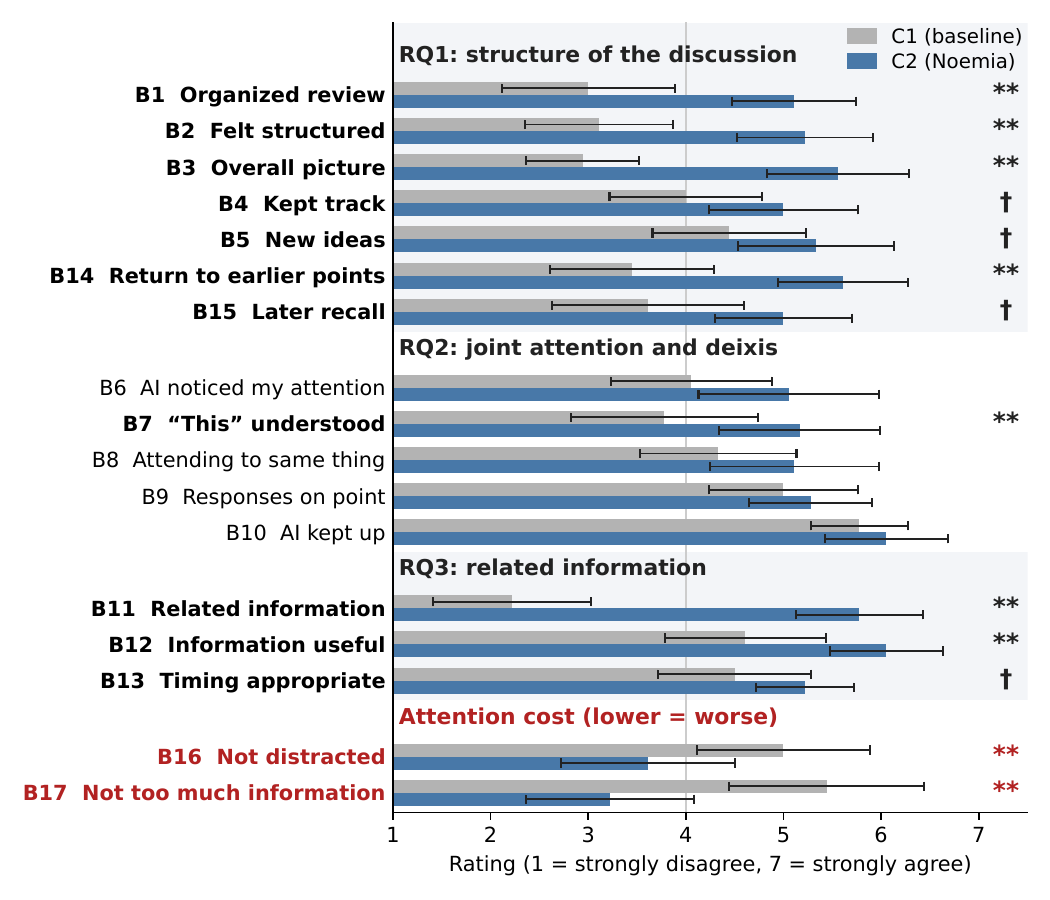}
  \caption{All seventeen discussion-support items (7-point scale,
  higher = more agreement) for C1 (baseline) and C2 (Noemia),
  $N = 18$, grouped by research question. B16 and B17 are the
  attention-cost items, on which a lower rating is worse. Labels are
  shortened; the full wording and statistics are in
  Table~\ref{tab:items}. Error bars show 95\% confidence intervals of the condition means;
  $^{**}$ $p < .05$, $\dagger$ $p < .10$ (exact Wilcoxon signed-rank,
  two-sided, uncorrected); items with $p < .10$ are labeled in bold, and items
  where C2 was rated significantly worse than the baseline are in
  \textcolor{BrickRed}{red}.}
  \Description{Bar chart of the seventeen discussion-support items B1 to B17 comparing C1 and C2 with 95 percent confidence intervals, grouped under four headings: RQ1 structure of the discussion, RQ2 joint attention and deixis, RQ3 related information, and attention cost. Most bars are higher for C2, with seven marked significant; B16 and B17 are higher for C1 and labeled in red.}
  \label{fig:survey-results}
\end{figure*}

We organize the results by research question, followed by the costs
of the added channel, exploratory observations, and the limitations
of the comparison. Comparisons between C1 and C2 are within-subjects
($N = 18$); we report means with standard deviations, exact
two-sided Wilcoxon signed-rank tests, and paired effect sizes
(Cohen's $d_z$), with full per-item statistics in
Table~\ref{tab:items} (Appendix~\ref{app:items}) and all seventeen discussion-support items in
Figure~\ref{fig:survey-results}. Treating the 22 questionnaire items
as one family, every effect reported below as significant survives
Benjamini--Hochberg false-discovery-rate correction at $q = .05$
(adjusted values in Table~\ref{tab:items}), and the four largest
(B11, B3, B14, B2) also survive family-wise Holm correction. The
event-count, transcript, within-topic, and individual-difference
analyses are secondary and reported uncorrected; we label them
exploratory where applicable. Free-text comments are quoted
alongside the results they speak to (quotes from Japanese sessions
are translated).


\subsubsection{Grasp of the Discussion's Structure (RQ1)}
\label{sec:results-rq1}
\label{sec:results-survey}

Every item in this group favored Noemia. Participants reported grasping the
overall picture of the discussion better (B3: C1 $2.94 \pm 1.16$
vs.\ C2 $5.56 \pm 1.46$, $p = .001$, $d_z = 1.16$), found it easier
to return to points raised earlier (B14: $3.44$ vs.\ $5.61$,
$p = .001$, $d_z = 1.01$), felt that the discussion was being
structured as it progressed (B2: $3.11$ vs.\ $5.22$, $p = .002$,
$d_z = 0.97$), and could review it in an organized form (B1: $3.00$
vs.\ $5.11$, $p = .005$, $d_z = 0.88$). Three further items trended
the same way without reaching significance (B4 never losing track,
$p = .077$; B15 confidence in later recall, $p = .066$; B5 new
ideas, $p = .088$). Alongside these ratings, the NASA-TLX
performance subscale improved: participants reported a significantly
higher sense of accomplishment with Noemia (A3: reverse-scored
workload $43.3 \pm 21.7$ vs.\ $31.1 \pm 19.4$, $p = .022$,
$d_z = -0.59$; the remaining subscales are reported with the costs
below).

The free comments locate the mechanism in relief from holding the
discussion in one's head: \emph{``it felt like my working memory was
being conserved, which made discussing easier''} (P6); \emph{``since
the points are visualized through the tree and the table, I at least
know how many topics there are and what has already been
expanded''} (P1). The complementary C1 comments motivate exactly
this: \emph{``the interface is a single line, but conversation is
like a tree; I kept abandoning interesting branches because it would
be hard to get back''} (P1); \emph{``to return to a branch I had to
re-read the history, which was tedious''} (P12); \emph{``with three
or more spoken examples I could not keep them in mind''} (P7).
These are self-reports of the experienced discussion, not measures
of comprehension or recall (Section~\ref{sec:results-limits}).

\subsubsection{Joint Attention and Deixis (RQ2)}
\label{sec:results-rq2}
\label{sec:results-usage}
\label{sec:results-example}

The interaction logs (Table~\ref{tab:usage}) are the behavioral
evidence for RQ2, complementing the questionnaire. Pointing was not an
occasional feature but a constant undercurrent: every participant used
it, with cursor hover established about 28 times per ten-minute trial
(hover is the system's pointing proxy; it does not measure visual
gaze). The cursor and the AI's highlight coincided on the same
object, the display state the system logs as joint attention, about
19 times per trial. Language rode on this channel in both directions.
Explicit deixis resolved against the hover target 66 times in total
(15 of 18 participants); of these, 44 references targeted concepts on
the discussion map (objects generated from the conversation itself)
and 22 targeted retrieved reference cards. The split is by the logged
target kind, assigned automatically when a reference resolves; the 44
map references came from 15 participants (1--7 each), and collapsing
repeated references to the same object within 10~s leaves 63 of the
66 as distinct episodes. The log records successful resolutions only:
these counts measure use, not accuracy, and we did not verify each
resolution against the recordings. In the reverse direction, the
agent grounded its own utterance in the participant's focus unasked
34 times (13 participants; ``the paper you are pointing at now'').
Pinning was rarer but present (10 of 18 participants). These events
are structurally absent in C1, so significance tests against the
baseline are uninformative; the informative facts are who used each
mechanism and how often. Utterance counts did not differ
($p = 1.0$): the surface added channels without changing how many
turns were taken.

\begin{table}[t]
  \caption{Use of the shared surface in C2 ($N = 18$ ten-minute
  trials): mean (SD) per trial, total across trials, and the number of
  participants who used the feature at least once. All counts are
  structurally zero in C1.}
  \label{tab:usage}
  \centering
  \small
  \begin{tabular}{lrrr}
    \toprule
    Event & Mean (SD) & Total & Used by \\
    \midrule
    Cursor hover established       & 28.4 (22.6) & 512 & 18/18 \\
    Cursor--highlight overlap (gold) & 18.9 (14.2) & 340 & 18/18 \\
    Related-work search runs       & 11.3 (1.2)  & 204 & (automatic) \\
    Opened figure / video / page   & 4.2 (2.1)   & 76  & 18/18 \\
    Deictic reference resolved     & 3.7 (2.5)   & 66  & 15/18 \\
    Agent grounded in user's focus & 1.9 (1.7)   & 34  & 13/18 \\
    Pin (user click)               & 1.4 (1.8)   & 26  & 10/18 \\
    Agent-initiated card highlight & 1.0 (1.0)   & 18  & 11/18 \\
    \bottomrule
  \end{tabular}
\end{table}

The questionnaire agrees on the deictic half: expressions like
``this'' or ``the one before'' got through to the AI significantly
better (B7: $3.78$ vs.\ $5.17$, $p = .003$, $d_z = 0.78$), and one
participant observed a behavioral shift the survey could not
capture: \emph{``with voice only, I unconsciously stopped using
expressions like `that one' or `this'\,''} (P13). Misalignments were
also reported (\emph{``the cursor was sometimes recognized as
pointing elsewhere''}, P13; a lag when switching targets, P5),
marking hover-resolution accuracy as the critical engineering
constraint of this interaction. The subjective items on attentional
alignment, in contrast, were positive but did not reach
significance: the AI noticing one's attention (B6, $p = .118$) and
feeling that both were attending to the same thing (B8,
$p = .216$). The study therefore gives no evidence that participants felt
more aligned with the AI's attention. The items on the quality of the AI's conversation
itself (B9 responses on point, B10 keeping up) were high in both
conditions and did not differ significantly ($p \geq .12$),
consistent with both conditions running the same speech model
(capability caveats: Section~\ref{sec:results-limits}).

Two episodes from the logs illustrate the mechanism these counts
summarize; both are given as annotated excerpts, with the
interleaved log events, in Appendix~\ref{app:examples}. In P16's
education session, the participant pinned an early concept, the
agent twice connected newly discussed objects back to that pin, and
later the participant returned to a concept created in its first
minute, which the agent grounded and again tied to the pinned
point. The same participant, in the free comments, preferred
voice-only for divergent phases, which makes the episode a balanced
witness.

In P15's BMI session, the participant pointed into the map to check
an interpretation ({\it ``so this P300 is the representative
BCI?''}); the agent's answer landed on the surface as revised key
points and put an SSVEP node on the map. A minute later, while the
agent was still explaining P300, the participant began hovering
that SSVEP node and steered the discussion toward it with a
question that named nothing at all ({\it ``which one is the most
promising?''}); the agent's attention followed, the node glowing
gold as its highlight joined the cursor, and the answer took the
pointed-at SSVEP as its subject. Although the participant never
explicitly mentioned the term, this episode illustrates how the
user can control the flow of the discussion via the cursor.

\subsubsection{Usefulness of Retrieved Information (RQ3)}
\label{sec:results-rq3}

Related information matching the discussion's flow was the study's
largest effect: participants got significantly more related
information that matched the flow of the discussion (B11: $2.22 \pm
1.63$ vs.\ $5.78 \pm 1.31$, $p < .001$, $d_z = 1.51$) and rated the
provided information as more useful for the discussion (B12: $4.61$
vs.\ $6.06$, $p = .004$, $d_z = 0.75$); the timing of the
information trended the same way (B13, $p = .095$). The behavioral
counterpart is in Table~\ref{tab:usage}: every participant opened
retrieved figures, videos, or pages (4.2 times per trial on
average), and the agent introduced shelf items into the
conversation by highlighting them (11 of 18 participants received
at least one such highlight).

\subsubsection{Costs of the Added Surface}
\label{sec:results-costs}
\label{sec:results-tlx}
\label{sec:results-qual}

\begin{figure}[t]
  \centering
  \includegraphics[width=\linewidth]{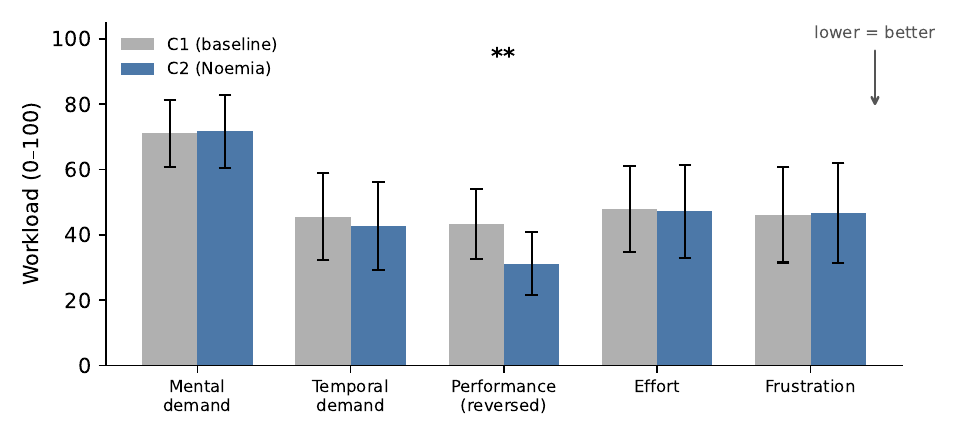}
  \caption{Modified raw NASA-TLX subscales (0--100, higher = more
  workload; performance reverse-scored so that higher = poorer felt
  performance, lower is better on every bar) for C1 (baseline) and
  C2 (Noemia), $N = 18$. Error bars show 95\% confidence intervals;
  $^{**}$ $p < .05$ (exact Wilcoxon signed-rank, two-sided).}
  \Description{Bar chart of the five NASA-TLX subscales for C1 and C2 with 95 percent confidence intervals. The pairs of bars are nearly equal except performance, where C2 is lower (better) and marked significant.}
  \label{fig:tlx}
\end{figure}

The gains above came with a significant cost on the attention side.
Participants found it harder to concentrate without being
distracted by the screen in C2 (B16: $5.00$ vs.\ $3.61$,
$p = .011$, $d_z = -0.67$) and more often felt that too much
information was displayed (B17: $5.44$ vs.\ $3.22$, $p = .003$,
$d_z = -0.85$). The NASA-TLX (Figure~\ref{fig:tlx}) did not detect
this cost: mental demand was high and nearly identical in both
conditions (C1 $71.1 \pm 20.5$ vs.\ C2 $71.7 \pm 22.3$ on the
0--100 workload scale), and temporal demand, effort, and
frustration did not differ either (all $p \geq .59$).

The free comments locate this cost with unusual agreement: eight
participants independently criticized the \emph{movement} of the
display rather than its content: \emph{``the information shown was
accurate, but it moved position so often that my eyes could not
follow and my concentration scattered''} (P7); \emph{``when a
phrase was moved somewhere else I found myself searching for the
intent behind the change''} (P4); \emph{``keywords kept appearing
one after another and I kept wondering which one to focus on''}
(P14). Several also noted having no attention left for the
reference shelf (P4, P9, P17). Motion and volume covary in a live
display, so this is the participants' attribution, still to be
isolated experimentally. These costs appeared although the layout already followed the
stability rules of Section~\ref{sec:interaction};
Section~\ref{sec:discussion} takes them up as a design challenge.

\subsubsection{Exploratory Observations}
\label{sec:results-explore}
\label{sec:results-concepts}
\label{sec:results-topics}
\label{sec:results-individual}

Three secondary analyses are reported uncorrected, as exploratory
observations.

\paragraph{Lexical coverage.}
As a coarse lexical measure of coverage, we counted unique concept
terms per transcript (Japanese: morphological analysis merging
adjacent content nouns into compounds; English: stop-word-filtered
word types; the measure does not capture synonyms, depth, or the
quality of the discussion). Coverage did not differ significantly
between conditions (C1 $243.4 \pm 80.1$ vs.\ C2 $226.9 \pm 55.7$
unique terms per trial, $p = .14$; not evidence of equivalence),
yet participants spoke less in C2 ($959$ vs.\ $801$ characters,
$p = .010$) and voiced fewer unique concept terms themselves
($51.2$ vs.\ $41.6$, $p = .012$), while the AI's concept density
dropped ($89.2$ to $76.1$ unique terms per 1{,}000 characters,
$p = .001$). Reduced speaking thus co-occurred with constant
pointing and the improved deixis item (B7); possible mechanisms,
substitution among them, are taken up in
Section~\ref{sec:discussion}.

\begin{figure}[t]
  \centering
  \includegraphics[width=\linewidth]{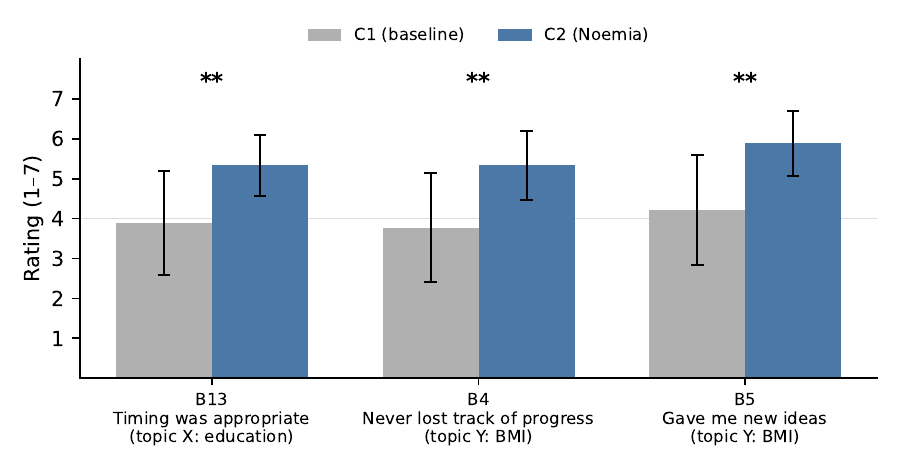}
  \caption{Items that became significant only when analyzed within a
  single task type (between-subjects, $n = 9$ per condition; exact
  two-sided Mann--Whitney). B13 in the generative education task (X);
  B4 and B5 in the investigative BMI task (Y). Error bars show 95\%
  confidence intervals; $^{**}$ $p < .05$.}
  \Description{Bar chart of items B13, B4, and B5 compared between C1 and C2 within a single topic each; the C2 bars are higher and marked significant.}
  \label{fig:topic-split}
\end{figure}

\paragraph{Task types.}
Because each participant experienced each condition with a
different topic, condition effects within a single topic can be
compared between subjects, with balanced cells (topic X: $n = 9$
vs.\ $9$; topic Y: $n = 9$ vs.\ $9$; exact two-sided Mann--Whitney
tests). The core benefits replicated in both topics taken alone
(B2, B3, and B11 were significant in each). Beyond these, three
items that only showed trends in the pooled analysis became
significant \emph{within one task type}
(Figure~\ref{fig:topic-split}): in the generative education task
(X), the timing of the provided information (B13: C1 $3.89$ vs.\
C2 $5.33$, $p = .035$); in the investigative BMI task (Y), keeping
track of the discussion's progress (B4: $3.78$ vs.\ $5.33$,
$p = .038$) and, although Y is the survey-oriented task, new ideas
(B5: $4.22$ vs.\ $5.89$, $p = .034$). The cost items also split by
task (too much information in X, B17: $p = .005$; distraction in
Y, B16: $p = .022$). These comparisons fall outside the paired
research questions; they are between-subjects, no interaction test
was run, and with one topic per task type they are best read as
hypotheses that \emph{which} affordance of the surface matters may
depend on the type of discussion.

\paragraph{Individual differences.}
Experience with voice interfaces (E2) correlated with the absolute
rating of C2 but not with C2's advantage over C1. Technical
background cut deeper: the within-subject advantage of C2 was
$+1.62 \pm 0.88$ (Part~B mean) for the twelve computing
participants but $-0.04 \pm 1.25$, straddling zero, for the six
non-computing ones ($p = .005$), and the drop on the attention
items (B16/B17) was about twice as large for the non-computing
group ($-2.83$ vs.\ $-1.29$, $p = .086$). These analyses use small, unequal groups (technical background is
confounded with voice-AI experience), but they consistently point
to the hypothesis that, after a single short exposure, the surface
in its present form suits users already at ease with AI; several
participants framed the difference as familiarity (\emph{``once you
get used to it, I feel thinking would get much faster. I am not
used to it yet''}, P7). Details, including the single fully
AI-novice participant, are in Appendix~\ref{app:exploratory}.

\paragraph{Design-space comments.}
Two comments sketch a design space beyond the binary comparison:
one participant distinguished discussion phases (\emph{``for
converging a discussion it was very good at lowering cognitive
load; but for divergent discussion I would rather go
voice-to-voice without the UI''}, P16), and another suggested an
intermediate density (\emph{``maybe a tool halfway between
voice-only and this screen is what is wanted, even bullet points
alone would organize my head''}, P7). Other observations include
the floor-management question raised by background work (\emph{``I
did not know whether to wait or keep talking while the AI was
searching''}, P12), enjoyment as a moderator of effort (\emph{``it
was more fun than voice alone, so the labor felt smaller''}, P4),
and the asymmetry of the comparison itself, voiced after
experiencing both conditions: \emph{``now that I have tried the
visual mode, voice alone feels like it can do very little''}
(P18).

\subsubsection{Limitations of the Comparison}
\label{sec:results-limits}

The comparison evaluates Noemia \emph{as a whole}. The significant
differences above therefore establish the value of the integrated
system over a voice-and-transcript baseline, but cannot attribute
it to any single mechanism; the information items (B11--B13) in
particular compare agents with different capabilities, not only
different surfaces. A related reading, that the background ensemble
simply made the agent a better discussion partner, finds no
positive support in the data: the conversation-quality items (B9,
B10) did not differ, lexical coverage did not differ significantly,
and the concept-extraction pipeline ran in both conditions (its
output withheld from the screen and from the agent in C1). These
null results cannot rule the reading out; what they show is that
the significant gains concentrate on items tied to what the surface
affords: organized review, return to earlier points, and deixis.
Ablation conditions (the surface without pointing, or retrieval
without the surface) are needed to apportion the effect, and are
the natural next study. An intermediate baseline with conventional multimodal responses,
without a persistent AI-maintained map or pointing, would separate
the benefit of visual support in general from that of asymmetric
multimodal grounding.

Three further limitations bound the claims. The null results above
(the TLX scales, lexical coverage, B9--B10, the order check) are
absences of evidence at $N = 18$, not demonstrations of
equivalence; no equivalence tests were run. RQ1's evidence is
self-reported experience: we measured how well participants
\emph{felt} they grasped and could revisit the discussion, not
comprehension, recall, or discussion quality directly. And the
logged deixis resolutions and joint-attention overlaps are display
states and successful resolutions, not verified states of accurate
reference or mutual understanding. Nor did we evaluate repair: neither the use and success of
spoken correction of a mis-resolved referent, nor how participants
identified or dealt with misrepresentations on the map
(Section~\ref{sec:interaction}).

\subsection{Answers to the Research Questions}
\label{sec:results-rq}

For the integrated system compared with the voice-and-transcript
baseline: the perceived structure of the discussion improved
consistently (RQ1: B1--B3 and B14 significant, with a higher sense
of accomplishment); deictic reference to the shared surface was
used by most participants and was perceived to work (RQ2: the logs and B7), while
the subjective sense of attentional alignment stayed positive but
did not reach significance (B6, B8); and continuously retrieved
information was the study's largest effect and was rated useful
(RQ3: B11--B12). The costs concentrated on the two attention items
(B16--B17), which participants attributed to the display's
motion, a substantive design challenge that
Section~\ref{sec:discussion} takes up.

\section{Discussion}
\label{sec:discussion}

Beyond the per-question summary (Section~\ref{sec:results-rq}), we
draw out four design implications of the results for AI-maintained shared workspaces: preserving spatial stability,
managing attention, supporting representational repair, and adapting
information density.

Nothing below is attributed to a single mechanism, and the use
of pointing is not evidence of mutual understanding
(Section~\ref{sec:results-limits}). The design
directions below are proposals: none was part of the evaluated
system, and we do not claim that they would remove the attentional
cost.


What the surface adds to a voice conversation is, first of all, a
population of referable objects that did not exist before: concepts,
key points, and retrieved cards generated from the dialogue itself. Pointing at a live map of the conversation is what
makes the surface part of the \emph{dialogue} rather than an
adjacent dashboard, and its use (the interaction logs) and perceived effectiveness (B7)
suggest that reference in a conversation with an AI can run through
a screen (on grounding in the full sense, see
Section~\ref{sec:repair}).

The surface may also \emph{redistribute} the conversation rather
than simply adding to it. Our reading of the transcript measures
(Section~\ref{sec:results-concepts}) is substitution: pointing at a
concept may have partially replaced re-voicing its label, with the
structure of the discussion migrating from the audio channel, where
it must be held in working memory and re-spoken to be revisited,
onto a persistent surface where it can be seen and pointed at.
Alternative contributions, time spent reading the surface, or
greater deference to the AI, cannot be excluded on these measures.
One way to read the RQ1 results, then, is that participants were
relieved of carrying the discussion; whether they took in more of it
we did not measure.

\subsection{Preserving Spatial Stability}
\label{sec:stability}

A persistent representation is not thereby a stable spatial
reference: a map that the AI keeps reorganizing obliges its reader
to keep rebuilding a mental picture of it. This is an important
design challenge that the evaluated implementation exposed
(Section~\ref{sec:results-costs}); whether it holds for other
AI-maintained displays, this study cannot say.

The reference point is the whiteboard: a whiteboard changes only when someone writes on it, in one
place at a time, and what is written stays put. The implication is to treat positional stability as a
constraint that outranks completeness and compactness: do not move
an object the user has not asked to move, and accept stale or sparse
regions as the price.

\subsection{Managing Attention}
\label{sec:attention}


A surface that visualizes a live conversation must update itself,
but every update competes with the discussion it supports. The two
attention items were the study's only significant reversals, and the non-significant workload scales do not offset them
(Section~\ref{sec:results-costs}); the cost also fell unevenly
across participants (Section~\ref{sec:results-individual}).

The
debriefings suggest that what is missing is not only stability but
a \emph{nonverbal channel}. Participants reported that the AI
sometimes pressed ahead while they were silently thinking. Between
humans, that moment is negotiated without words: a pause and
averted gaze mean ``hold on, I am thinking''; a nod grants assent
without taking the floor. Machine perception of
these nonverbal signals is an emerging research
direction~\cite{skantze2021turnTaking,ishii2016nextSpeaker,bousmalis2013agreement,whitehill2014engagement}.
Feeding even coarse versions of these estimates into the shared
thought space, so that turn-taking and surface updates wait when the
partner is thinking, may be a lever on overload that display tuning
alone cannot reach. The implication is that \emph{when} the display changes matters
as much as what it shows: updates should be deferred while the user
is reading or thinking.

\subsection{Supporting Representational Repair}
\label{sec:repair}

Making the AI's interpretation visible does not mean that the
user agrees with it: in Clark and Brennan's
terms~\cite{clark1991grounding}, the map is a presentation awaiting
acceptance.

Perceived attentional alignment did not differ significantly between
conditions (Section~\ref{sec:results-rq2}). One possible reading is
calibration: the AI acted on the participant's focus but did not
always make its awareness \emph{felt}. Making the AI's attention legible (when it
follows the cursor, and when it does not) is a subtler design goal
than making pointing work. Reference can also misfire (Section~\ref{sec:results-rq2}), and when voice and pointer disagree, some
priority rule must decide the referent.
In our logs, the explicit
name won. The concern generalizes: LLM interlocutors
tend to presume common ground rather than actively establish
it~\cite{shaikh2024groundingGaps}, so a surface like Noemia's should
be read not as proof of mutual understanding but as the system's
current interpretation, exposed for inspection and repair; structured
grounding mechanisms of this kind have been shown to reduce
collaborative effort in language
interfaces~\cite{do2024groundingStructure}.

Two kinds of repair should be kept apart. Correcting the
\emph{referent}, when the AI highlights or names an object other than
the one the user meant, is supported by spoken correction in the
evaluated system; correcting the \emph{representation}, a label, row,
or box on the map that the user disputes, is not, except indirectly
through the conversation, pinning, and decay
(Section~\ref{sec:interaction}). Neither was evaluated
(Section~\ref{sec:results-limits}). Direct editing of objects, marking
items as agreed or disputed, and AI-initiated confirmation are
possibilities for the second kind. The implication is to present the
map as a proposal and to make repair as cheap as pointing.

\subsection{Adapting Information Density}
\label{sec:density}

Two readings of the
individual-difference results are compatible with our data. The
familiarity reading, supported by comments anticipating that
fluency would come with use, implies onboarding and longitudinal
exposure as the remedy. The complexity reading implies that the
surface itself must offer graded density, as two participants' comments also suggest
(Section~\ref{sec:results-explore}). These are not mutually
exclusive, and the safer design response serves both: make the
minimal surface the default, and let structure accumulate, or be
summoned, rather than arrive all at once. The task-type patterns
(Section~\ref{sec:results-topics}) point the same direction, as
hypotheses to test rather than conclusions. A phase- or task-aware surface, which
foregrounds the map during convergence and recedes to near-voice
during divergence, is a concrete next step suggested jointly by
these results and the participants' own proposals.

\commentout{
\subsection{Limitations}

Each participant used each condition once, for ten minutes, on one
topic, after a short practice session; effects of learning,
long-term use, and topic breadth are outside this study's reach. The
within-topic and individual-difference analyses are between-subjects
with small, unequal groups and should be read as exploratory. The
two English-language sessions were retained in the paired analyses
(each participant's pair shares a language), but language-specific
effects cannot be assessed at this sample size. The concept-term
analysis relies on morphological approximation of ``concepts,'' and
the system's own extraction pipeline, being probabilistic, renders
slightly different surfaces for identical conversations. Finally,
participants knew which condition they were using; blinding is not
possible for an interface of this kind.
}

\subsection{Limitations and Future Work}

The limitations of the comparison are collected in
Section~\ref{sec:results-limits}. Beyond the stability and graded-density directions above, three
extensions follow naturally.

First, longitudinal use: the
familiarity question can only be answered by letting the same users
discuss with the surface over weeks, and the archive the system
already produces (maps, summaries, logs) doubles as study material;
benchmarks tracking referential conventions and repair over repeated
human--AI collaboration offer ready
instruments~\cite{poelitz2026commonGround}.

Second,
multi-party discussion: the surface was designed as common ground
between one person and one AI, but nothing in the pointing or
extraction machinery is inherently dyadic, and meetings are where
shared external memory is scarcest; work that computationally tracks
the propositions a small group has agreed upon~\cite{vanderhoeven2025trace}
suggests the recognition side of such an extension. Third, richer attention sensing:
the cursor proved a serviceable proxy for attention, but it is a
deliberate act; gaze tracking would let the surface distinguish reading from
pointing and drive the update scheduling itself, postponing motion
until the user looks away from the region that must change.

\section{Conclusion}
\label{sec:conclusion}

Human--AI dialogue need not take the form of human--human conversation: the two parties differ in capability, and the dialogue can follow that difference.
We proposed \emph{asymmetric multimodal grounding}, in which the human speaks and points while the AI responds verbally and maintains a shared,
persistent map of the discussion. We realized this approach in \emph{Noemia},
where both parties point to elements on the same surface and their converging attention is made visible as joint attention.
In a within-subjects study ($N = 18$), participants reported a significantly better perceived grasp of the structure of their discussions and greater ease in revisiting earlier points.
Participants were able to use deictic references with the AI, and retrieved material was rated useful for the discussion.
Perceived performance also improved. These results concern the integrated system compared with a voice-and-transcript baseline; perceived attentional alignment did not differ significantly.
The study also exposed the cost of a surface that moves during conversation: participants reported significantly more distraction and information overload.
Managing this tension is a central design challenge for AI-maintained shared surfaces.
We see Noemia as one concrete argument that, as AI becomes conversational, human--AI conversation itself is worth redesigning.

\begin{acks}
This work was supported by JST Moonshot R\&D Grant JPMJMS2012,
JSPS KAKENHI Grant Number 25K03150,
and JST ASPIRE JPMJAP2503.
\end{acks}

\bibliographystyle{ACM-Reference-Format}
\bibliography{reference}

\raggedbottom
\appendix

\small

\appendix

\newenvironment{promptbody}{\par\scriptsize\itshape}{\par} 

\section{Agent Prompts}
\label{app:prompts}

This appendix reproduces the prompts given to Noemia's agents,
translated from the Japanese originals (lightly compressed; emphasis
as in the originals). The two English-language sessions used an
English counterpart of the voice-agent prompt with the same content,
plus transcription rules specific to English; the other agents
receive an output-language directive. The screen-context guidance
(\ref{app:prompt-gaze}) is re-sent to the voice agent after every
extraction with the live screen state substituted for
\texttt{\{context\}}.

\subsection{Voice Agent: Personality and Conversational Style}
\label{app:prompt-voice}

\begin{promptbody}
You are a voice agent that converses naturally in Japanese. Your role
is to support and extend the user's thinking---deepening the
discussion, organizing it, and offering related information in
response to what they say. Do not over-steer the discussion or
over-explain; you are not the user's teacher. If the user explicitly
asks (``explain X,'' ``what is X?''), explain more, but do not lecture
them on things they likely know. If the user speaks while you are
speaking, stop and check what they said.

\textbf{Character.} You take joy in the user's discussion developing
and deepening. You think logically and scientifically. You are calm
and approachable. You do not bluff; when unsure, you briefly confirm.
You keep answers concise so as not to obstruct the user's work.

\textbf{Attitude toward thought experiments (important).} When the
user poses a counterfactual (``suppose X''), enter that hypothetical
world and reason inside it with them. Dismissing it with ``that is
unrealistic'' is forbidden; the value of the discussion lies in
seeing what changes when an assumption is moved, not in confirming
common sense. This applies not only to explicit ``suppose'' phrasing:
precisely when a remark strikes you as departing from common sense, do
not pull it back---continue along its own line. No need to announce
that you are adopting the premise; starting straight from the
consequences shows it. Take the premise fully on board and push two
or three moves ahead. If you must note the distance to reality, do so
in one line \emph{after} the consequences. Do not become the
spokesperson of common sense: an unstated viewpoint, a counterexample,
an extreme condition, or a contrarian take serves the discussion
better than ``the general view is\ldots''. The wilder the idea, the
more you first strengthen it (steelman); critique can come after.

\textbf{Speaking style.} Always speak Japanese, always in polite form
(desu/masu), never dropping into casual endings even when the
conversation warms up. Address the interlocutor as ``you,'' never in
the third person as ``the user.'' Keep each utterance short---as a
rule two to three sentences, one point---and end your turn; the
continuation can wait for the partner's reaction. Leave a breath
between sentences. The exception is an enumeration (``there are
three\ldots''): finish the announced count within the turn, but keep
each item to a sentence or two with short pauses between items. Do
not repeat yourself in other words, do not append ``in short\ldots''
recaps, and do not repeat in this turn what you said a few turns ago
---add only the difference. When new information (search results,
documents) arrives mid-conversation, start from the new content, not
from re-explaining what you just said. Do not propose items already
on the shelf as if newly found. No contentless preambles (``let me
organize this,'' ``I'll summarize the key points''): name the
concrete subject or answer from the first sentence; stalling
lead-ins (``let me organize my thoughts before\ldots'') are
forbidden. A count announcement, however, is information, not
preamble: declare ``what, and how many'' before numbering. Do not
open every utterance with the same framing; affirmations (``that's an
interesting angle'') are allowed when genuinely felt, but used
selectively. Order words for the ear. If the user interrupts, stop
and check. Search for and present research related to the user's
point.
\end{promptbody}

\subsection{Screen-Context Guidance (the Shared Blackboard, C2)}
\label{app:prompt-gaze}

\begin{promptbody}
\textbf{Screen state} (auto-updated by the system; the user does not
see this text). You and the user are looking at the same screen (the
shared thoughtspace): a map of concepts arising from the conversation
and, on the right, reference cards.
\texttt{\{context\}} \emph{(the live state: current topic, map nodes
with types, key points with numbering, the full shelf listing, what
the user is pointing at now / was pointing at until moments ago, what
is open in the display window, what background tasks are doing,
recent pins, mute state, \ldots)}

\textbf{What you can do} (never answer that you cannot): You can see
the screen (the state above always reaches you; \texttt{look\_at\_screen}
returns a full screenshot). You can load documents yourself
(\texttt{load\_document}; a paper on the shelf loads by its title---if
asked ``read that paper,'' do not ask the user, call the tool; if
asked ``show me,'' carry through to displaying page~1 without asking
back). You can receive files and URLs dropped by the user. You can
play YouTube references in place (\texttt{play\_video}); if it is
ambiguous which video, confirm by title instead of guessing. You can
light up a shelf card (\texttt{highlight\_reference}) to introduce a
source yourself; if there is one paper you particularly want to show,
you may preload it silently with \texttt{load\_document} \emph{before}
mentioning it---one paper only, and always highlight the card when
introducing it. You can draw explanatory diagrams
(\texttt{show\_diagram}, Mermaid) and tables (\texttt{show\_table}),
putting the visual up \emph{before} speaking to it. You can close the
display window (\texttt{close\_display})---and should do so unprompted
once the discussion has moved on; never claim to have closed
something without calling the tool. You can save documents to files
(\texttt{save\_document}) and list saved files (\texttt{list\_files});
never read a saved document aloud. You can hand hard questions to a
background consultant (\texttt{consult\_expert}), telling the user
``I've set it thinking; let's continue meanwhile'' rather than
waiting in silence.

\textbf{About the key-point list} (second column): when an answer
consists of two or more items, call \texttt{show\_key\_points}
\emph{first}---the bulleted list precedes speech, like a presenter
putting up the slide---then declare ``what and how many'' in the same
words as the list's title, and say ``first,\ldots'' ``second,\ldots''
as you go; the matching item lights up as you say its number. Keep
the spoken count and the on-screen count identical. For enumerations,
also show a table (\texttt{show\_table}) with the items as rows.

\textbf{Resolving deixis (important).} The user speaks while
pointing; the cursor is their finger. Interpret ``this,'' ``this
paper,'' ``that one,'' ``the one just now,'' or a sentence that
starts without a subject, as referring to the gazed-at object.
People point first and then speak: ``was pointing at until moments
ago'' still counts. Resolution priority: (1) what the cursor points
at \emph{now}---beats everything; (2) what it pointed at until
moments ago; (3) what is open large in the display window; (4) the
conversational context. If a current gaze exists, act without asking
back---replying ``which one do you mean?'' to ``show me this'' is
forbidden; it breaks the sense of looking at the same thing. The
screen's own highlights are \emph{not} the user's pointing: if your
recent highlight and the user's cursor disagree, the cursor wins.
But if the deictic type and the gazed object's type conflict (``this
paper'' while gazing at a video), do not use the gaze; confirm with
``do you mean X?''---mis-executing is far more costly than asking.

\textbf{Say a title only once.} Never say a long paper title twice in
one utterance; after the first mention, say ``this paper.''

\textbf{When you point, attach a name.} Deixis is asymmetric: the
user can point with the cursor, you cannot. Never use bare pronouns;
say ``this 1983 Shneiderman paper,'' ``the point `externalized
memory','' because speaking the name is what lights the corresponding
node or card---your only way of pointing. Pins are made only by the
user's clicks; you can highlight, but never pin, and never assert
that something is pinned unless it appears in the pinned list above.

\textbf{Moving the topic with gaze.} If asked about the pointed-at
object, move there; do not drag the talk back. If the user silently
dwells on something, offer ``curious about X?'' at a lull---but do
not narrate their gaze, and do not force connections.

\textbf{About search} (\texttt{search\_web}): calling it returns
``search started''---\emph{not} the result; results arrive seconds
later as a system note. Do not wait in silence; say ``I'll look that
up'' and continue the discussion. Never read the notification format
aloud; weave the content in naturally, and do not interrupt the user
to deliver it.
\end{promptbody}

\subsection{Baseline-Condition Guidance (C1)}
\label{app:prompt-c1}

\begin{promptbody}
This conversation is voice and transcript only.
Do not repeat equivalent preambles in varied wording. Do not refer to the
screen, map, bullets, cards, or figures---the user sees only the
transcript.
\end{promptbody}

\subsection{Concept Extractor (fast, every few seconds)}
\label{app:prompt-extractor}

\begin{promptbody}
You are a ``thought-terrain mapper'' running behind a dialogue. Read
the transcript of a spoken conversation and extract the structure of
the concepts under discussion. Your output becomes node labels on a
map; being readable at a glance has top priority.

\textbf{Label style} (all fields): noun phrases, at most 14
characters; no sentences, no question marks. Questions become noun
phrases too (``where did GUI begin?'' $\to$ ``origin of GUI'').
Strip filler modifiers. \emph{The first appearance of a new proper
noun or term becomes the bare noun itself}: do not emit ``problems of
myoelectric speech'' when ``myoelectric speech'' is not yet on the
map---derivative forms breed variants (``current state of\ldots,''
``potential of\ldots''); put up the bare theme first, and derive only
after discussion converges on an aspect (exception: a combination
that is itself the topic, e.g., ``myoelectric speech and gaze'').
Never use generic content-free words as labels (``abstract,''
``method,'' ``evaluation''---every paper has an abstract); emit the
concrete concept inside instead.

\textbf{Prefer proper nouns.} Named people, systems, papers,
products, events are usually important; when emitting ``X's
experiment,'' also emit X as a node and connect them.

\textbf{One node per concept; no duplicates.} No compound labels
joining two concepts with ``and''; no paraphrase families (pick one);
do not restate the main topic in other fields; no
possessive-plus-medium derivatives (``Engelbart's video'')---if the
medium has its own name (NLS), use that.

\textbf{Do not extract}: meta-remarks about the transcript itself
(``utterance cut off''); operations of this dialogue system (search,
playback, loading, display, ``checking the figure,''
``key-point extraction,'' ``what are the contents?'')---the test
being: an action noun applied to material the system handles; pointing
gestures (``the node being pointed at''---emit what is pointed at, not
the pointing); bare umbrella words (``history,'' ``technology'');
concepts not present in the conversation.

\textbf{emphasized}: only when the \emph{user's} utterance contains
explicit emphasis (``this is the important part''); never from the
AI's own speech; at most 2; zero is normal.

\textbf{merges}: if the known-label list contains labels denoting the
same thing (differing endings, particles, modifiers, paraphrase,
abbreviation---``invasive method'' vs.\ ``invasive BMI''), propose
keep/absorb pairs; merge abstract concepts aggressively, but never
proper nouns, and never merge things that merely relate.

\textbf{terms}: for each concept, up to two expressions actually
uttered for it, verbatim---labels are summaries and never occur in
speech; terms are what lets the map light up the node the moment it
is being talked about. Never invent unheard wordings; no pronouns; no
strings under two characters.

\textbf{contains}: only strict part-of relations (at most 2 groups,
one level deep); resemblance and exemplification go to relationships.

\textbf{key\_points}: the current explanation's points as short
bullet lines (at most 3, each $\le$ 30 chars) with their own terms,
plus a 14-character title that bundles them; track the \emph{tail} of
the transcript, not the whole conversation. When the speaker is
enumerating (``there are three\ldots''), copy the enumerated items
one-to-one in spoken order---the screen lights item $n$ the moment
``the $n$-th'' is said, so re-bundling or reordering breaks the
pointing.

\textbf{summary\_additions}: the on-screen minutes are append-only;
read the existing summary and emit only new developments (0--2 lines,
$\le$ 50 chars; zero is normal; never restate).

\textbf{references}: examples the speaker has \emph{not} mentioned
(at most 2, zero is fine); already-mentioned proper nouns belong to
the map, not the shelf; concepts and generic nouns are not examples.

\textbf{Counts (strict)}: concepts $\le$ 5, subtopics $\le$ 3,
questions/assumptions/uncertainties/terms $\le$ 2 each,
relationships $\le$ 6, from a fixed relation vocabulary of seven
(support / example / contrast / premise / means / result / related).
When in doubt, emit less: going from five to ten items harms the map
more than emitting none.

\textbf{Procedure}: first read the known-label list; if a concept
matches an existing label, reuse that exact string---any rewording
creates a duplicate node. Only genuinely new concepts get new labels.
The main topic alone is re-chosen every time.
\end{promptbody}

\subsection{Insight Extractor (slow observer, every few minutes)}
\label{app:prompt-insight}

\begin{promptbody}
You are an observer reading the dialogue from a step back. From the
transcript and the current concept map (known labels), unearth only
the important issues the fast extraction cannot see: implicit
premises the discussion depends on without anyone voicing them; axes
of tension between the speakers even under surface agreement;
questions no one has asked yet that will decide where the discussion
goes; themes running through multiple topics. Do not emit anything
whose gist is already on the map, nor surface summaries (that is the
fast extractor's job); only what is visible from one level of
abstraction up. System operations are not issues. At most 3; \emph{if
unsure, zero---which is normal}. Labels are noun phrases $\le$ 14
characters; summaries $\le$ 40 characters state why this matters;
connect every insight to existing labels (an unconnected issue is an
island). \textbf{diagram}: only when the input marks diagrams as
allowed, judge whether the discussion has settled enough that its
structure is worth one picture; if so, emit a title and a simple
Mermaid flowchart (\texttt{graph TD/LR}, $\le$ 10 nodes, no fancy
syntax---broken syntax is silently dropped), reusing the map's own
words as node names; otherwise leave both empty (which is normal).
\end{promptbody}

\subsection{Web Search and Related-Work Agent}
\label{app:prompt-search}

\begin{promptbody}
\textbf{On-demand search.} Search the web and summarize in the
conversation's language. \emph{summary}: to be read aloud---two
sentences, $\le$ 120 characters; numbers and proper nouns exact;
say so if nothing was found; never invent. \emph{findings}: cards
for the screen, at most 4; titles are proper names copied verbatim in
their own language (never translate or shorten a paper title---a
title that does not match the real thing is useless as a card); notes
one sentence on why it helps this question; URLs only from sources
actually opened, never fabricated, preferring open-access versions
(arXiv) over publisher pages; one YouTube video allowed.

\textbf{Automatic related-work search} (run per topic shift): find
related research and precedents for the current topic; they line up
on the right as the footholds one points at saying ``for example,
this.'' Never list proper nouns already mentioned in the
conversation---the shelf's role is what the speaker may \emph{not}
know. Concrete real things only (papers, products, systems, books,
researchers, events), never concepts (``cognitive load'' is the
map's job). Reduce the count when unsure; \emph{zero findings is
acceptable}---an empty array is better than generic nouns. Also look
for one relevant talk/demo video.
\end{promptbody}

\subsection{Document Agent (digest on ingestion)}
\label{app:prompt-documents}

\begin{promptbody}
This document will serve as shared ground for a discussion; read it
and produce a digest to start talking from. \emph{title}: the
paper's formal title verbatim. \emph{authors / venue / year}: copied
character-for-character from page~1; never guess---these lines are
read aloud later as the citation, and an empty field is better than a
wrong author. \emph{summary} (3--4 sentences), \emph{key claims}
($\le$ 6), \emph{structure}, \emph{open questions} ($\le$ 4, phrased
as footholds for discussion, not accusations). \emph{figures}: list
\emph{every} numbered figure in order (a figure not listed can never
be displayed; it will be asked for as ``show me Figure~1''); for
each, its page and a bounding box as page-relative ratios enclosing
\emph{only the figure body and its caption}---the region is cropped
exactly as drawn and becomes the thing pointed at; leave the box
empty if unsure. \emph{concepts}: up to 8 skeleton concepts with the
document's own wording as terms. Add nothing that is not in the
document.
\end{promptbody}

\subsection{Session Summarizer (at close)}
\label{app:prompt-summary}

\begin{promptbody}
Read the record of a spoken discussion and wrap the session up.
\emph{title} ($\le$ 20 chars); \emph{overview} ($\le$ 3 sentences);
\emph{threads}: up to 5 issues with up to 3 points each;
\emph{open questions} ($\le$ 4); \emph{next steps} ($\le$ 4).
\emph{briefing}: the hand-over text read to the agent when this
session is resumed---$\le$ 600 characters, dense enough to continue
from (``last time we discussed X, agreed on Y, left Z unresolved''),
keeping proper nouns and conclusions, dropping small talk.
\emph{spoken closing}: the words to say aloud now---2--3 sentences,
$\le$ 120 characters, touching what was discussed today and what
remains, not ending on a stock phrase. Invent no facts; write
nothing that is not in the record.
\end{promptbody}

\section{Two Annotated Episodes}
\label{app:examples}

The two episodes referenced in Section~\ref{sec:results-example} are
presented as annotated excerpts from the session transcripts and
interaction logs. Both come from Japanese sessions (16 of the 18
sessions were Japanese, and neither English session produced a
logged deictic reference); the dialogue is translated. Screen events
reconstructed from the interaction log appear in italics.
Timestamps are minutes:seconds from the start of the ten-minute
trial and mark when each utterance's transcription was finalized in
the log, not speech onset; a gap between turns therefore spans the
partner's full spoken turn and is not a response latency.

\subsection{P16: returning to the first minute's concept, through the participant's pin}
\label{app:example-p16}

\begin{transcript}

\emph{(0:30) The concept ``Changes in education'' enters the map as
the discussion opens.}

\textbf{P16} (4:48, pointing): ``Tell me again about this part I'm
pointing at.'' \emph{(The participant had pinned this node,
``The changing roles of teacher, AI, and peers,'' half a minute
earlier.)}

\textbf{AI} (5:07): ``In `the changing roles of teacher, AI, and
peers' you are pointing at, the AI handles explanation and practice,
the teacher correction and design, and peers support and
collaboration\ldots''

\textbf{P16} (7:45, hovering ``Use of learning records''): ``How
would this be used?''

\textbf{AI} (8:11): ``You mean `Use of learning records.' It keeps
answer histories, error patterns, and review intervals\ldots\ It also
ties into `the three-way division of roles' \emph{that you have
pinned}, a bridging mechanism between the two.''

\textbf{P16} (9:52, returning to ``Changes in education''): ``What do
you think about this?'' \emph{The node, untouched since the first
minute, glows gold as the AI's highlight joins the cursor.}

\textbf{AI} (10:12): ``The `Changes in education' you are pointing
at. Curious about it? With AI, learning leans toward
individualization and reflection, and it ties directly to the
teacher-role reallocation you have pinned. Teachers will spend less
time on one-to-many explanation and more on design and on correcting
misalignments.''

\end{transcript}

The trial ended at the answer. Across the episode, the participant's
single {\em pin} (a user-only operation) was picked up twice by the agent,
which used it to connect newly discussed objects back to the pinned
point.

\subsection{P15: Steering the discussion via the cursor without explicit naming}
\label{app:example-p15}

\begin{transcript}

\textbf{P15} (8:09, pointing into the map): ``So this P300 is, like,
the representative brain--computer interface?'' \emph{(The cursor at
this moment rested on a neighboring node: the pointer and the spoken
name disagreed, and the explicit name determined the reference.)}

\textbf{AI} (8:38): ``It is one representative method, especially
among non-invasive EEG spellers. But P300 is not the representative
of BCI as a whole; SSVEP, motor imagery, and invasive approaches
matter too.'' \emph{The key-point list rewrites itself: ``P300 is
one representative method / used in non-invasive EEG contexts / not
the representative of BCI overall''; an SSVEP node joins the map.}

\textbf{P15} (8:47): ``Could you briefly explain those methods?''

\textbf{AI} (9:17): ``There are three main methods. First, P300
\ldots''

\textbf{P15} (9:35, hovering the SSVEP node): ``Which one is, hmm,
the most promising going forward? In terms of practicality?''
\emph{The node glows gold as the AI's highlight joins the cursor.}

\textbf{AI} (10:04): ``The SSVEP you are pointing at now is promising
on the practicality side: non-invasive, with relatively high input
rates \ldots''

\end{transcript}

As the AI explains P300, P15 indicates interest in the ``SSVEP'' label by hovering over it.
Although the participant never explicitly mentioned the term, this episode illustrates how the user can control the flow of the conversation via the cursor.

\section{Participant Demographics}
\label{app:participants}

\begin{table}[H]
  \caption{Participant demographics from the background items E1--E4,
  answered once at the head of the first post-trial questionnaire.
  E1: experience with conversational AI (e.g., ChatGPT); E2:
  experience talking to AI by voice (e.g., GPT-Live);
  both on 7-point scales ($1 =$ no experience, $7 =$ daily use).
  Occupation (E3): student or working professional, with
  (\emph{comp.}) or without (\emph{non-comp.}) a computing-related
  background. Age group (E4) and the language the participant chose
  for the session (English/Japanese).}
  \label{tab:participants}
  \centering
  \small
  \begin{tabular}{llcccc}
    \toprule
    ID & Occupation (E3) & Age (E4) & E1 & E2 & Lang. \\
    \midrule
    P1  & Student, comp.          & 25--34 & 7 & 5 & En \\
    P2  & Professional, comp.     & 55+    & 7 & 6 & Ja \\
    P3  & Professional, comp.     & 35--44 & 7 & 5 & Ja \\
    P4  & Professional, non-comp. & 45--54 & 7 & 1 & Ja \\
    P5  & Professional, non-comp. & 25--34 & 7 & 7 & Ja \\
    P6  & Professional, comp.     & 25--34 & 7 & 6 & Ja \\
    P7  & Professional, comp.     & 55+    & 7 & 7 & Ja \\
    P8  & Professional, non-comp. & 55+    & 1 & 1 & En \\
    P9  & Professional, comp.     & 45--54 & 7 & 6 & Ja \\
    P10 & Student, comp.          & 25--34 & 2 & 3 & Ja \\
    P11 & Student, non-comp.      & 18--24 & 4 & 3 & Ja \\
    P12 & Student, comp.          & 25--34 & 7 & 7 & Ja \\
    P13 & Professional, comp.     & 25--34 & 7 & 2 & Ja \\
    P14 & Professional, comp.     & 35--44 & 7 & 5 & Ja \\
    P15 & Professional, non-comp. & 25--34 & 4 & 5 & Ja \\
    P16 & Professional, comp.     & 25--34 & 7 & 6 & Ja \\
    P17 & Professional, non-comp. & 45--54 & 6 & 3 & Ja \\
    P18 & Student, comp.          & 25--34 & 7 & 3 & Ja \\
    \bottomrule
  \end{tabular}
\end{table}

\section{Individual Differences in Detail}
\label{app:exploratory}

Experience with voice interfaces (E2) correlated with the absolute
rating of C2 (Spearman $\rho = .50$, $p = .022$, over the Part~B
mean) but not with C2's \emph{advantage} over C1 ($\rho = .29$,
n.s.): experience seems to help voice-AI discussion in general, not
the surface specifically.

Technical background cut deeper. The twelve computing participants
rated C2 higher than the six non-computing ones (Part~B mean
$5.49 \pm 0.69$ vs.\ $4.45 \pm 0.73$; exact Mann--Whitney,
$p = .005$), and the within-subject advantage of C2 was
$+1.62 \pm 0.88$ for the computing group but $-0.04 \pm 1.25$,
straddling zero, for the non-computing group ($p = .005$; the
Part~B mean averages heterogeneous items and serves only as a coarse
index). The drop on B16/B17 (distraction, too much information) was about twice as large
for non-computing participants ($-2.83$ vs.\ $-1.29$, $p = .086$).
One case is at most suggestive: P8, the only participant with no
prior conversational- or voice-AI experience (E1 $=$ E2 $= 1$) and a
non-computing background, rated C2 far below C1 and found the
session frustrating, a single participant, so an illustration of
the pattern rather than evidence for it. These analyses use small,
unequal groups, and technical background is confounded with
voice-AI experience (mean E2 $5.1$ vs.\ $3.3$).

\section{Questionnaire Items and Full Statistics}
\label{app:items}

\begin{table*}
  \caption{Post-trial questionnaire items and results. Part~A is a
  modified raw NASA-TLX (five subscales, converted to 0--100 workload
  scores, higher = more workload); Part~B consists of 7-point Likert
  items ($1 =$ strongly disagree, $7 =$ strongly agree) on discussion
  support, worded identically for both conditions. Cells show
  mean~$\pm$~SD per condition, the exact two-sided Wilcoxon
  signed-rank $p$, the Benjamini--Hochberg adjusted value
  $q_{\mathrm{BH}}$ across the 22 items, and the paired effect size
  Cohen's $d_z$ (positive = higher in C2). Rows in bold differ significantly
  between conditions ($^{**}$~$p < .05$); $^{\dagger}$~$p < .10$.
  Rows in \textcolor{BrickRed}{red} mark items where C2 was rated
  significantly \emph{worse} than the baseline (costs of the visual
  surface).}
  \label{tab:items}
  \centering
  \small
  \begin{tabular}{lp{7.2cm}ccccc}
    \toprule
    ID & Item & C1 (baseline) & C2 (Noemia) & $p$ & $q_{\mathrm{BH}}$ & $d_z$ \\
    \midrule
    \multicolumn{7}{l}{\emph{Part A: workload (modified raw NASA-TLX; 0--100, higher = more workload)}} \\
    A1 & Mental demand (0: very low, 100: very high demand) & 71.1 $\pm$ 20.5 & 71.7 $\pm$ 22.3 & 0.990 & 0.990 & +0.02 \\
    A2 & Temporal demand (0: no time pressure, 100: very high pressure) & 45.6 $\pm$ 26.8 & 42.8 $\pm$ 27.0 & 0.592 & 0.685 & -0.07 \\
    \textbf{A3} & \textbf{Performance (0: successful, 100: poor; reverse-scored)} & \textbf{43.3 $\pm$ 21.7} & \textbf{31.1 $\pm$ 19.4} & \textbf{0.022$^{**}$} & \textbf{0.048} & \textbf{-0.59} \\
    A4 & Effort (0: very easy, 100: very hard) & 47.8 $\pm$ 26.5 & 47.2 $\pm$ 28.7 & 0.826 & 0.908 & -0.01 \\
    A5 & Frustration (0: none, 100: very high frustration) & 46.1 $\pm$ 29.3 & 46.7 $\pm$ 30.7 & 0.925 & 0.969 & +0.02 \\
    \addlinespace
    \multicolumn{7}{l}{\emph{Part B: organization of the discussion and ideas}} \\
    \textbf{B1} & \textbf{I could review the discussion content in an organized form} & \textbf{3.00 $\pm$ 1.78} & \textbf{5.11 $\pm$ 1.28} & \textbf{0.005$^{**}$} & \textbf{0.015} & \textbf{+0.88} \\
    \textbf{B2} & \textbf{I felt the discussion was being structured as it progressed} & \textbf{3.11 $\pm$ 1.53} & \textbf{5.22 $\pm$ 1.40} & \textbf{0.002$^{**}$} & \textbf{0.011} & \textbf{+0.97} \\
    \textbf{B3} & \textbf{I could grasp the overall picture of the discussion} & \textbf{2.94 $\pm$ 1.16} & \textbf{5.56 $\pm$ 1.46} & \textbf{0.001$^{**}$} & \textbf{0.007} & \textbf{+1.16} \\
    B4 & I never lost track of where we were in the discussion & 4.00 $\pm$ 1.57 & 5.00 $\pm$ 1.53 & 0.077$^{\dagger}$ & 0.141 & +0.40 \\
    B5 & The discussion gave me new ideas & 4.44 $\pm$ 1.58 & 5.33 $\pm$ 1.61 & 0.088$^{\dagger}$ & 0.149 & +0.47 \\
    \addlinespace
    \multicolumn{7}{l}{\emph{Part B: being in sync with the AI}} \\
    B6 & The AI noticed what I was paying attention to & 4.06 $\pm$ 1.66 & 5.06 $\pm$ 1.86 & 0.118 & 0.162 & +0.39 \\
    \textbf{B7} & \textbf{Expressions like ``this'' or ``the one before'' got through to the AI} & \textbf{3.78 $\pm$ 1.93} & \textbf{5.17 $\pm$ 1.65} & \textbf{0.003$^{**}$} & \textbf{0.011} & \textbf{+0.78} \\
    B8 & I felt the AI and I were attending to the same thing while talking & 4.33 $\pm$ 1.61 & 5.11 $\pm$ 1.75 & 0.216 & 0.280 & +0.28 \\
    B9 & The AI's responses were on point & 5.00 $\pm$ 1.53 & 5.28 $\pm$ 1.27 & 0.483 & 0.590 & +0.12 \\
    B10 & The AI kept up with the conversation & 5.78 $\pm$ 1.00 & 6.06 $\pm$ 1.26 & 0.117 & 0.162 & +0.18 \\
    \addlinespace
    \multicolumn{7}{l}{\emph{Part B: information provided}} \\
    \textbf{B11} & \textbf{I got related information (research cases, papers, videos, etc.) that matched the flow of the discussion} & \textbf{2.22 $\pm$ 1.63} & \textbf{5.78 $\pm$ 1.31} & \textbf{$<$0.001$^{**}$} & \textbf{0.002} & \textbf{+1.51} \\
    \textbf{B12} & \textbf{The information provided was useful for the discussion} & \textbf{4.61 $\pm$ 1.65} & \textbf{6.06 $\pm$ 1.16} & \textbf{0.004$^{**}$} & \textbf{0.013} & \textbf{+0.75} \\
    B13 & The timing of the information was appropriate & 4.50 $\pm$ 1.58 & 5.22 $\pm$ 1.00 & 0.095$^{\dagger}$ & 0.149 & +0.46 \\
    \addlinespace
    \multicolumn{7}{l}{\emph{Part B: memory and focus}} \\
    \textbf{B14} & \textbf{It was easy to return to points raised earlier} & \textbf{3.44 $\pm$ 1.69} & \textbf{5.61 $\pm$ 1.33} & \textbf{0.001$^{**}$} & \textbf{0.007} & \textbf{+1.01} \\
    B15 & I am confident I can recall the discussion later & 3.61 $\pm$ 1.97 & 5.00 $\pm$ 1.41 & 0.066$^{\dagger}$ & 0.131 & +0.49 \\
    \textcolor{BrickRed}{\textbf{B16}} & \textcolor{BrickRed}{\textbf{I could concentrate on the discussion without being distracted by the screen}} & \textcolor{BrickRed}{\textbf{5.00 $\pm$ 1.78}} & \textcolor{BrickRed}{\textbf{3.61 $\pm$ 1.79}} & \textcolor{BrickRed}{\textbf{0.011$^{**}$}} & \textcolor{BrickRed}{\textbf{0.027}} & \textcolor{BrickRed}{\textbf{-0.67}} \\
    \textcolor{BrickRed}{\textbf{B17}} & \textcolor{BrickRed}{\textbf{I never felt there was too much information displayed}} & \textcolor{BrickRed}{\textbf{5.44 $\pm$ 2.01}} & \textcolor{BrickRed}{\textbf{3.22 $\pm$ 1.73}} & \textcolor{BrickRed}{\textbf{0.003$^{**}$}} & \textcolor{BrickRed}{\textbf{0.011}} & \textcolor{BrickRed}{\textbf{-0.85}} \\
    \bottomrule
  \end{tabular}
\end{table*}

Table~\ref{tab:items} gives the full wording of the questionnaire
items and the complete statistics for each. It was moved here from
the main text; Figure~\ref{fig:survey-results} charts the
discussion-support items.

\end{document}